\documentclass{article}
\usepackage{arxiv}
\usepackage{wrapfig}
\usepackage[utf8]{inputenc}
\usepackage[T1]{fontenc}
\usepackage{amsmath,amssymb,amsthm}
\usepackage{graphicx}
\usepackage{booktabs}
\usepackage{tabularx}
\usepackage{algorithm}
\usepackage{algpseudocode}
\usepackage{microtype}
\usepackage[round, authoryear, semicolon]{natbib}\usepackage[colorlinks,linkcolor=blue,citecolor=blue,urlcolor=blue]{hyperref}

\usepackage[colorinlistoftodos,textsize=tiny, textwidth=1in]{todonotes}
\usepackage[font=small]{caption}
\usepackage{siunitx}
\numberwithin{equation}{section}
\numberwithin{algorithm}{section}
\newtheorem{proposition}{Proposition}[section]
\newtheorem{lemma}[proposition]{Lemma}

\newcommand{\E}{\mathbb{E}}
\newcommand{\R}{\mathbb{R}}
\newcommand{\F}{\mathcal{F}}
\newcommand{\G}{\mathcal{G}}
\newcommand{\Ahat}{\widehat{A}}
\newcommand{\T}{^{\!\top}}
\newcommand{\Ffil}{\mathbb{F}}
\newcommand{\Gfil}{\mathbb{G}}

\newcommand{\What}{{\widehat{W}}}

\makeatletter
\g@addto@macro\normalsize{\abovedisplayshortskip 4\p@ \@plus 3\p@ \belowdisplayshortskip 6\p@ \@plus 3\p@ \@minus 3\p@}
\makeatother
\renewcommand{\undertitle}{}
\renewcommand{\headeright}{}

\title{Learning to Filter and Control: A Deep FBSDE Approach to Partial Information}
\author{Bilal Saleh Husain \\
Department of Statistical and Actuarial Sciences, University of Western Ontario
\\
\texttt{bhusain4@uwo.ca}
\And 
Sebastian Jaimungal \\
Department of Statistical Sciences,   University of Toronto \& \\
Oxford-Man Institute for Quantitative Finance, University of Oxford
\\
  \texttt{sebastian.jaimungal@utoronto.ca}}
\date{}

\begin{document}

\maketitle

\begin{abstract}
Stochastic control problems with latent factors arise naturally in many applications involving decision-making under uncertainty, yet they often do not admit closed-form optimal strategies. Moreover, when the state space is high-dimensional, or when the filter has no closed form, approximating optimal controls often proves challenging. Here, we propose a deep learning method that scales well with dimension and can handle settings where no closed-form filters are available. In our approach, a recurrent neural network first learns the filter from simulated paths of the latent factor and the observations. We then use a deep Picard iteration to solve the forward-backward stochastic differential equation that characterizes the optimal control, with the learned filter in place of the exact one. We test the method on two classes of control problems with latent information: multi-asset optimal execution, with both linear and nonlinear filters, and portfolio selection. Through extensive numerical experiments with up to $50$ assets, we demonstrate that the learned policies are close to optimal, with mean relative control errors below 2.5\% and estimated mean relative value losses below 0.05\%.
\end{abstract}


\section{Introduction}
\label{sec:introduction}

In real-world settings, stochastic control problems often involve latent factors, i.e., processes that affect the dynamics of the state but are not themselves observed by the agent. In trading and portfolio selection, for example, expected returns are latent factors that must be inferred from prices. The agent's strategy, however, must depend only on what is observed; hence, the control problem is one with partial information. In many models, the optimal strategy depends on the latent factor only through its conditional expectation given the agent's observable information. This conditional expectation is often called the filter.

Stochastic control under partial information is well studied, see, e.g.,~\cite{bensoussan1992stochastic}. In finance, it has been applied to portfolio selection with unknown expected returns~\citep{gennotte1986optimal, lakner1998optimal, bauerle2005portfolio, brendle2006portfolio, bjork2010optimal, xiong2021mean, franco2022discrete, gabih2025portfolio}, to optimal trading and liquidation with latent factors~\citep{ekstrom2016optimal, cartea2016incorporating, bismuth2019portfolio, casgrain2019trading, colaneri2020optimal}, to algorithmic trading and entropy-regularized control with a latent drift~\citep{donnelly2020optimal, donnelly2024exploratory, wu2024broker}, and to mean-field games for algorithmic trading~\citep{casgrain2020mean,bergault2025mean}. Two difficulties arise in solving such problems: (i) with many assets the problem is high-dimensional, and (ii) the filter admits a tractable finite-dimensional representation only in special cases, such as a linear Gaussian factor or a finite-state Markov chain~\citep{liptser2001statistics}.

The first difficulty is not limited to partial information. With or without a latent factor, the optimal control is typically characterized by a partial differential equation (PDE) or by a forward-backward stochastic differential equation (FBSDE), but classical numerical methods for both suffer from the curse of dimensionality.

Deep learning has made many high-dimensional stochastic control and PDE problems tractable. Among the seminal contributions, ~\cite{han2016deep} parameterize the strategy directly by a neural network and optimize the objective criterion, while~\cite{e2017deep} and~\cite{han2018solving} exploit the representation of high-dimensional PDEs as backward stochastic differential equations and approximate their solutions along simulated paths. Since these  works, numerous neural network-based approaches have been developed (see the survey article~\cite{germain2023neural}). More recently, Picard iteration has been combined with neural network regressions to address different forms of coupling in FBSDEs. The deep Picard method of~\cite{han2026deep} solves semilinear parabolic PDEs (equivalently, uncoupled FBSDEs) through a sequence of regressions that iteratively update the backward components, in the spirit of the forward scheme of~\cite{bender2007forward}. In contrast, \cite{antunes2025deep} introduce an outer Picard iteration and use elicitability to solve McKean--Vlasov FBSDEs with common noise. Whereas the former Picard iteration resolves the nonlinear dependence of the backward equation on its solution, the latter additionally resolves the distributional coupling inherent in McKean--Vlasov dynamics. All these approaches, however, are developed under full information and do not explicitly address the interplay between filtering and control that arises in the presence of latent factors.

For the second difficulty pertaining to obtaining the filter, neural networks have been trained to approximate the filter from sample paths~\citep{herrera2021neural, wang2021deep, krach2026optimal}. \cite{lauriere2026particle}~represent the conditional distribution of a controlled hidden state by a particle system, learn the control with networks, and compare it with an explicit optimal control in a one-dimensional linear-quadratic problem. \cite{macri2025deep}~estimate the regime probabilities of a trading signal with a recurrent network and learn the trading strategy by reinforcement learning. To compute a Nash equilibrium among investors,~\cite{deng2024relative} estimate the unobserved expected return with a recurrent network and solve the resulting FBSDE with a deep BSDE solver. All these works either approximate the filter without solving a control problem or learn the control without comparing it with an optimal strategy in high dimension.

In this paper, we propose a deep learning method to solve high-dimensional stochastic control problems with latent factors without requiring the filter in closed form. The method has two stages. In the first stage, a recurrent neural network learns the filter from simulated paths of the latent factor and the observations. As the filter is the $L^2$-projection of the factor onto the observed information, it may be learned by minimizing a mean squared error. We assume the agent's actions affect neither the latent factor nor the observations, so that the filter can be learned before the control problem is solved. In the second stage, deep Picard iteration solves the FBSDE that characterizes the optimal control, with the learned filter in place of the exact one. For coupled FBSDEs, we add an outer iteration similar to~\cite{bender2008time} and~\cite{antunes2025deep}. We also assume the optimal control depends on the latent factor only through the filter, as is the case in the models considered in this paper.

We test the method on two problems with known optimal strategies. The first is multi-asset optimal execution with a latent drift in prices. We formulate this problem, characterize its optimal strategy by an FBSDE for a general latent factor, and then solve the system semi-explicitly for an Ornstein--Uhlenbeck (OU) factor and a Markov chain. The second is the portfolio selection problem of~\cite{brendle2006portfolio}, for which we derive an FBSDE by the martingale optimality principle. The exact filter in the OU case is the Kalman--Bucy filter~\citep{liptser2001statistics} while in the Markov chain case it is the Wonham filter~\citep{wonham1964some}. These serve as references to compare the learned filter with. We find that the learned strategies are close to optimal for dimensions of up to $50$ assets.\footnote{The code is available at \url{https://github.com/bilalhusain126/deep-partial-info}.}

The remainder of the paper is organized as follows. In Section~\ref{sec:method}, we present the method. In Sections~\ref{sec:execution} and~\ref{sec:portfolio}, we present the execution and portfolio selection problems, and in Section~\ref{sec:results} the numerical results. Section~\ref{sec:conclusion} concludes. The proofs and the numerical details are in the appendices.
\section{Neural Filtering and Deep Picard Iteration}
\label{sec:method}

In this section, we provide the problem setting and present the two stages of the method. We introduce the setting in Section~\ref{sec:method-problem} and the forward-backward system in Section~\ref{sec:method-fbsde}. We then describe how the filter is learned in Section~\ref{sec:method-filter} and how the FBSDE is solved by deep Picard iteration in Section~\ref{sec:method-picard}. Algorithm~\ref{alg:method} summarizes the method.

\subsection{Setting}
\label{sec:method-problem}

We work on a completed filtered probability space $(\Omega, \G, \Gfil = (\G_t)_{t \in [0,T]}, \mathbb{P})$, satisfying the usual conditions, where $T > 0$ is a fixed finite horizon.

The latent factor is a square-integrable process $A = (A_t)_{t \in [0,T]}$, $A_t \in \R^d$. The agent does not observe $A$ but instead observes a corrupted  process $F = (F_t)_{t \in [0,T]}$, $F_t \in \R^d$, which satisfies the SDE
\begin{equation}
  \label{eq:obs}
  dF_t = A_t \, dt + \eta_t \, dW_t ,
\end{equation}
where $W = (W_t)_{t \in [0,T]}$ is a $d$-dimensional $\Gfil$-Brownian motion and $\eta = (\eta_t)_{t \in [0,T]}$, $\eta_t \in \R^{d \times d}$, is a volatility process. We assume that $\eta$ is adapted to the filtration generated by $F$ and that $\eta_t$ is invertible. We take $\Gfil$ to be the filtration generated by $F$ and $A$, that is, $\G_t = \sigma\{(F_s, A_s) : 0 \le s \le t\}$.

The agent chooses a control $u = (u_t)_{t \in [0,T]}$, $u_t \in \R^{d_u}$. As the agent observes only $F$, admissible controls must be adapted to the filtration $\Ffil = (\F_t)_{t \in [0,T]}$ generated by $F$, where $\F_t = \sigma\{F_s : 0 \le s \le t\} \subseteq \G_t$. A control is admissible if it is $\Ffil$-adapted and square integrable, and we write $\mathcal{A}$ for the set of admissible controls. We denote by $X = (X_t)_{t \in [0,T]}$, $X_t \in \R^{d_X}$, a controlled state process with initial value $X_0$ and dynamics that are affected by $u$ and $F$.

\begin{wrapfigure}{r}{0.6\textwidth}
\begin{minipage}{\linewidth}
\begin{algorithm}[H]
  \caption{Learned filter and deep Picard iteration}
  \footnotesize
  \label{alg:method}
        \begin{algorithmic}[1]
    \Statex \textbf{Input:} coefficients $\mu, \sigma, f, \Phi$; iterations $K_A$, $L$, $K$; paths $M_A$, $M$
    \Statex \textbf{Output:} filter network $\mathcal{N}_A(\cdot\,; \phi)$, backward networks $\mathcal{N}_Y(\cdot\,; \theta)$, $\mathcal{N}_Z(\cdot\,; \psi)$
    \Statex \vspace{-0.5\baselineskip}
    \Statex \textit{Learn the filter}
    \For{$n = 1, \dots, K_A$}
      \State simulate $M_A$ paths of $(A, F)$
      \State update $\phi$ by a gradient step on $\mathcal{L}_A(\phi)$ in~\eqref{eq:filter-empirical-loss}
    \EndFor
    \Statex \vspace{-0.5\baselineskip}
    \Statex \textit{Solve the FBSDE}
    \For{$\ell = 1, \dots, L$} \Comment{$L = 1$ if uncoupled}
      \State simulate $M$ paths of $F$
      \State compute $\Ahat^{\phi, (m)}$ with $\mathcal{N}_A$, and $\Delta \What^{(m)}$ by~\eqref{eq:innovation-increments}
      \State simulate $X^{(m)}$ by~\eqref{eq:coupled-forward}
      \For{$k = 0, \dots, K-1$}
        \State compute $Y^{(m, k)}$ with $\mathcal{N}_Y$, and $Z^{(m, k)}$ with $\mathcal{N}_Z$
        \State compute the targets $\mathcal{T}^{(m, k+1)}$ by~\eqref{eq:picard-target}
        \State update $\theta$ by minimizing $\mathcal{L}_Y(\theta)$ in~\eqref{eq:picard-regression}
        \State update $\psi$ by minimizing $\mathcal{L}_Z(\psi)$ in~\eqref{eq:picard-z-regression} \Comment{only if $Z$ is needed}
      \EndFor
    \EndFor
  \end{algorithmic}
\end{algorithm}
\end{minipage}
\end{wrapfigure}
We consider a class of stochastic control problems in
which the dynamics depend on partially observed latent
factors. Rather than specifying a particular form of
the objective criterion, we focus on problems for which
the optimal control admits a characterization in terms
of a system of forward-backward stochastic differential
equations (FBSDEs).

Such characterizations may arise through different
approaches, including the stochastic maximum principle, dynamic programming, and the martingale optimality principle. Accordingly, the backward components may represent adjoint processes, value processes, or suitable transformations thereof, depending on the underlying control problem.

Our starting point is that, after filtering the latent
factors and reformulating the problem in terms of
observable quantities, the optimal control is
characterized by an FBSDE of the form in \eqref{eq:generic-fbsde} below. For the test problems considered here, we derive the appropriate FBSDE from a specific form of the objective criterion.

\subsection{Forward-backward system}
\label{sec:method-fbsde}

As admissible controls are $\Ffil$-adapted, we characterize the optimal control by an FBSDE whose processes are $\Ffil$-adapted.  To this end, define the filter $\Ahat_t := \E[A_t \mid \F_t]$ and introduce the innovation process $\What = (\What_t)_{t \in [0,T]}$
defined by
\begin{equation}
  \label{eq:innovation}
  \What_t = \textstyle\int_0^t \eta_s^{-1} \big( dF_s - \Ahat_s \, ds \big).
\end{equation}
By construction, both $\Ahat$ and $\What$ are $\Ffil$-adapted.  
By~\eqref{eq:innovation}, $F$ may be written as solving $dF_t = \Ahat_t \, dt + \eta_t \, d\What_t$. 
By the innovations theorem and the Fujisaki--Kallianpur--Kunita martingale representation theorem (see \citealp[Propositions 2.30 and 2.31] {bain2009fundamentals}), $\What$ is a $d$-dimensional $\Ffil$-Brownian motion with respect to which square-integrable $\Ffil$-martingales admit a stochastic integral representation.

Motivated by the separation principle in partially
observed stochastic control
(see \citealp{bensoussan1992stochastic}), we assume
that the conditional mean $\Ahat_t$ is a sufficient
statistic for the latent factor in determining the
optimal control. Moreover, we restrict our attention
to settings in which $\Ahat$ admits a closed
finite-dimensional Markovian representation
(see \citealp[Chapter 6]{bain2009fundamentals})
of the form
\begin{equation*}
  d\Ahat_t = \mu_A(t,\Ahat_t)\,dt
  + \sigma_A(t,\Ahat_t)\,d\What_t
\end{equation*}
for suitable functions $\mu_A$ and $\sigma_A$.
The examples considered in this paper satisfy
these assumptions. Moreover, these assumptions are also satisfied by a variety of models beyond the examples considered in this paper, including finite-state models with affinely independent latent states under Wonham filtering \citep{wonham1964some}, as well as certain Bayesian learning models with non-Gaussian priors \citep{ekstrom2015bayesian}.

We consider problems where the solution of the optimal stochastic control problem leads to an FBSDE of the form
\begin{equation}
  \label{eq:generic-fbsde}
  \left\{
  \begin{aligned}
    dX_t &= \mu(t, X_t, \Ahat_t, Y_t, Z_t) \, dt + \sigma(t, X_t, \Ahat_t, Y_t, Z_t) \, d\What_t , \qquad X_0 \text{ given} , \\[2pt]
    -dY_t &= f(t, X_t, \Ahat_t, Y_t, Z_t) \, dt - Z_t \, d\What_t , \\[2pt]
    Y_T &= \Phi(X_T, \Ahat_T) ,
  \end{aligned}
  \right.
\end{equation}
with $Y_t \in \R^{d_Y}$ and $Z_t \in \R^{d_Y \times d}$. The optimal control is a function of $(t, X_t, \Ahat_t, Y_t, Z_t)$. The system is coupled if the forward equation depends on $Y$ or $Z$, and uncoupled otherwise. Throughout, we assume that the coefficients of the FBSDE system are such that it admits a unique adapted solution in an appropriate integrability class. Next, we describe how the filter may be learned.

\subsection{Learning the filter}
\label{sec:method-filter}

In the first stage, we learn the filter from simulated paths of the latent factor and observations. As the control affects neither $A$ nor $F$, the filter can be learned before the control problem is solved.

We write $L^2(\F_t)$ for the space of square-integrable $\F_t$-measurable random variables. The filter is the $L^2$-projection of $A_t$ onto $L^2(\F_t)$, so that
\begin{equation}
  \label{eq:filter-loss}
  \Ahat_t = \operatorname*{argmin}_{\xi \in L^2(\F_t)} \; \E\big[ |\xi - A_t|^2 \big] ,
\end{equation}
where $|\cdot|$ is the Euclidean norm. Every element of $L^2(\F_t)$ is a functional of the observed path up to time $t$. By~\eqref{eq:filter-loss}, therefore, the filter is the function of the observed path that best predicts $A_t$ in the mean square sense.

Next, we describe how the filter is learned. We simulate paths of $(A, F)$ on a time grid $t_i = i \Delta t$, $i = 0, \dots, N$ with $\Delta t = T/N$ and define $\Delta F_i = F_{t_{i+1}} - F_{t_i}$. As the filter depends on the entire observed path, we approximate it by a recurrent neural network (RNN) $\mathcal{N}_A(\cdot\,; \phi)$ with parameters $\phi$. At each time $t_i$, the inputs are $\Delta F_0, \dots, \Delta F_{i-1}$ and the target is $A_{t_i}$. We write $\Ahat^\phi_{t_i} = \mathcal{N}_A(\Delta F_0, \dots, \Delta F_{i-1}; \phi)$ for the output of the network. At $t_0$ nothing is observed, so $\Ahat^\phi_{t_0} = \E[A_0]$.

At each optimization step, we simulate $M_A$ paths $(A^{(m)}, F^{(m)})_{m=1}^{M_A}$ and compute the sample mean square error
\begin{equation}
  \label{eq:filter-empirical-loss}
  \mathcal{L}_A(\phi) = \frac{1}{M_A N} \sum_{m=1}^{M_A} \sum_{i=1}^{N} \Big| \Ahat^{\phi, (m)}_{t_i} - A^{(m)}_{t_i} \Big|^2,
\end{equation}
where $\Ahat^{\phi, (m)}_{t_i}=\mathcal{N}_A(\Delta F_0^{(m)}, \dots, \Delta F_{i-1}^{(m)}; \phi)$. We then update $\phi$ by a gradient step on the sample mean squared error, i.e., if using a stochastic gradient descent (SGD) step, we update $\phi \leftarrow \phi - \beta\, \nabla_\phi \mathcal{L}_A(\phi)$, where $\beta$ is a learning rate. We perform $K_A$ optimization steps.  At a fixed time discretization, the population minimizer corresponds to the conditional expectation given the discretely sampled observations, which approximates the continuous-time filter as the grid is refined.

\subsection{Deep Picard iteration}
\label{sec:method-picard}

In the second stage, we solve the FBSDE by deep Picard iteration~\citep{antunes2025deep, husain2025deep}, with the learned filter in place of the exact one. A related scheme in the PDE setting, without latent factors, appears in~\citet{han2026deep}. We describe the iteration for uncoupled systems in Section~\ref{sec:method-uncoupled}, the computation of $Z$ in Section~\ref{sec:method-z}, and the outer iteration for coupled systems in Section~\ref{sec:method-coupled}.

\subsubsection{Uncoupled systems}
\label{sec:method-uncoupled}

Integrating the backward equation of~\eqref{eq:generic-fbsde} from $t$ to $T$ and substituting the terminal condition gives
\begin{equation*}
  Y_t = \Phi(X_T, \Ahat_T) + \int_t^T f(s, X_s, \Ahat_s, Y_s, Z_s) \, ds - \int_t^T Z_s \, d\What_s .
\end{equation*}
We then take the conditional expectations of both sides, conditional on $\F_t$, to obtain
\begin{equation}
  \label{eq:picard-fixed-point}
  Y_t = \E\!\left[ \Phi(X_T, \Ahat_T) + \int_t^T f(s, X_s, \Ahat_s, Y_s, Z_s) \, ds \;\Big|\; \F_t \right] .
\end{equation}
The right-hand side of~\eqref{eq:picard-fixed-point} depends on $(Y, Z)$, so~\eqref{eq:picard-fixed-point} is a fixed-point problem. We solve it by Picard iteration. Given the $k$-th iterate $(Y^{(k)}, Z^{(k)})$, the next iterate is
\begin{equation}
  \label{eq:picard-update}
  Y^{(k+1)}_t = \E\!\left[ \Phi(X_T, \Ahat_T) + \int_t^T f\big(s, X_s, \Ahat_s, Y^{(k)}_s, Z^{(k)}_s\big) \, ds \;\Big|\; \F_t \right].
\end{equation}
Thus, each iterate is a conditional expectation and, as for the filter, can be estimated by minimizing a mean squared error over simulated paths.

To this end, we simulate $M$ paths of $F$ and apply the trained filter network to each. This gives the learned filter paths $\Ahat^{\phi, (m)}$, $m = 1, \dots, M$. On the same paths, we compute the innovation increments
\begin{equation}
  \label{eq:innovation-increments}
  \Delta \What^{(m)}_i = \eta_{t_i}^{-1} \big( \Delta F^{(m)}_i - \Ahat^{\phi, (m)}_{t_i} \Delta t \big) ,
\end{equation}
and simulate $X^{(m)}$ by the Euler--Maruyama scheme driven by these increments.

Note that the learned innovation increments are not, in general, increments of a Brownian motion. Denoting the increments computed using the exact and learned filters by $\Delta\widehat W_i$ and $\Delta\widehat W_i^\phi$, respectively, we have
\[
    \Delta\widehat W_i^\phi-\Delta\widehat W_i
    =
    \eta_{t_i}^{-1}
    (\widehat A_{t_i}-\widehat A_{t_i}^\phi)\Delta t.
\]
Here, both innovation processes are reconstructed on the grid by cumulatively summing their respective increments. Consequently, if $\eta^{-1}$ is uniformly bounded, then
\[
    \mathbb E\left[
        \max_{0\leq i\leq N}
        |\widehat W_{t_i}^\phi-\widehat W_{t_i}|^2
    \right]
    \leq
    T\|\eta^{-1}\|_\infty^2
    \mathbb E\left[
        \sum_{i=0}^{N-1}
        |\widehat A_{t_i}-\widehat A_{t_i}^\phi|^2
        \Delta t
    \right].
\]
Thus, the mean squared filtering error controls the error in the reconstructed innovation process. This introduces an additional source of approximation error when solving the FBSDE with the learned filter.

With the exact filter, $(X_t,\Ahat_t)$ is a Markov
process. Provided the Picard iteration is initialized
with Markovian functions, the Markovian representation
of the backward components is preserved across
iterations (see, e.g.,
\citealp[Section 4.1]{elkaroui1997backward}).
Consequently, the conditional expectation
in~\eqref{eq:picard-update} depends on $\F_t$ only
through $(X_t,\Ahat_t)$, and there exists a
deterministic function $v^{(k+1)}$ -- a decoupling field -- such that
\[
  Y^{(k+1)}_t = v^{(k+1)}(t,X_t,\Ahat_t).
\]
We approximate this decoupling field by a feedforward
neural network $\mathcal{N}_Y(\cdot\,;\theta)$
with parameters $\theta$. On path $m$ at time $t_i$, the input to the network is $(t_i, X^{(m)}_{t_i}, \Ahat^{\phi, (m)}_{t_i})$. Its target $\mathcal{T}^{(m, k+1)}_i$ is the expression inside the conditional expectation in~\eqref{eq:picard-update}, with the integral replaced by a Riemann sum and $Z^{(m, k)}$ computed as in Section~\ref{sec:method-z}. That is,
\begin{equation}
  \label{eq:picard-target}
  \mathcal{T}^{(m, k+1)}_i := \Phi\big(X^{(m)}_{t_N}, \Ahat^{\phi, (m)}_{t_N}\big) + \sum_{j=i}^{N-1} f\big(t_j, X^{(m)}_{t_j}, \Ahat^{\phi, (m)}_{t_j}, Y^{(m, k)}_{t_j}, Z^{(m, k)}_{t_j}\big) \, \Delta t .
\end{equation}
The conditional expectation of this target given $\F_{t_i}$ is the discretized right-hand side of~\eqref{eq:picard-update}. Although the learned filter need not itself be Markovian, we use it as a proxy for the exact filter when approximating the Markovian decoupling fields. We train $\mathcal{N}_Y$ by minimizing the mean squared error
\begin{equation}
  \label{eq:picard-regression}
  \mathcal{L}_Y(\theta) = \frac{1}{M N} \sum_{m=1}^{M} \sum_{i=0}^{N-1} \Big| \mathcal{N}_Y\big(t_i, X^{(m)}_{t_i}, \Ahat^{\phi, (m)}_{t_i}; \theta\big) - \mathcal{T}^{(m, k+1)}_i \Big|^2 .
\end{equation}
The new iterate is $Y^{(m, k+1)}_{t_i} = \mathcal{N}_Y(t_i, X^{(m)}_{t_i}, \Ahat^{\phi, (m)}_{t_i}; \theta)$.

We run $K$ Picard iterations. At each iteration, we initialize the network with the parameters of the previous iterate. If $f$ depends on neither $Y$ nor $Z$, the target~\eqref{eq:picard-target} does not depend on the previous iterate, so a single iteration is sufficient.

\subsubsection{Computing $Z$}
\label{sec:method-z}

When $Z$ appears in the BSDE driver $f$ or is required to recover the optimal control, we compute $Z^{(k+1)}$ from $Y^{(k+1)}$ and the innovation increments following the approach of~\cite{antunes2025deep} and~\cite{husain2025deep}. Over one time step, the Euler discretization of the backward equation~\eqref{eq:generic-fbsde} gives
\begin{equation*}
  Y_{t_{i+1}} - Y_{t_i} \approx - f(t_i, X_{t_i}, \Ahat_{t_i}, Y_{t_i}, Z_{t_i}) \, \Delta t + Z_{t_i} \Delta \What_i ,
\end{equation*}
where $\Delta \What_i = \What_{t_{i+1}} - \What_{t_i}$. Right multiplying by $\Delta \What_i\T$, taking the conditional expectation given $\F_{t_i}$, and re-arranging gives
\begin{equation*}
  Z_{t_i} \approx \frac{1}{\Delta t} \, \E\big[ (Y_{t_{i+1}} - Y_{t_i}) \, \Delta \What_i\T \mid \F_{t_i} \big] .
\end{equation*}
Recall from Section~\ref{sec:method-uncoupled}, $Y$ admits
a Markovian representation. Moreover, the Markovian
structure of the forward dynamics implies that the
conditional joint distribution of
$(X_{t_{i+1}},\Ahat_{t_{i+1}},\Delta\What_i)$
given $\F_{t_i}$ depends only on
$(X_{t_i},\Ahat_{t_i})$.
Consequently, the conditional expectation above
admits a representation as a deterministic function
of $(t_i,X_{t_i},\Ahat_{t_i})$, consistent with the
Markovian representation of the backward martingale
integrand in Markovian FBSDEs
(see \citealp[Section 4.1]{elkaroui1997backward}).
Hence, we approximate it by a second feedforward network $\mathcal{N}_Z(\cdot\,; \psi)$ with parameters $\psi$. After $\mathcal{N}_Y$ is trained at iteration $k+1$, the target of $\mathcal{N}_Z$ on path $m$ at time $t_i$ is
\begin{equation}
  \label{eq:picard-z}
  \mathcal{T}^{Z, (m, k+1)}_i = \frac{1}{\Delta t} \big( Y^{(m, k+1)}_{t_{i+1}} - Y^{(m, k+1)}_{t_i} \big) \big( \Delta \What^{(m)}_i \big)\T ,
\end{equation}
with $Y^{(m, k+1)}_{t_N} = \Phi(X^{(m)}_{t_N}, \Ahat^{\phi, (m)}_{t_N})$. We train $\mathcal{N}_Z$ by minimizing the mean squared error
\begin{equation}
  \label{eq:picard-z-regression}
  \mathcal{L}_Z(\psi) = \frac{1}{M N} \sum_{m=1}^{M} \sum_{i=0}^{N-1} \Big| \mathcal{N}_Z\big(t_i, X^{(m)}_{t_i}, \Ahat^{\phi, (m)}_{t_i}; \psi\big) - \mathcal{T}^{Z, (m, k+1)}_i \Big|^2 ,
\end{equation}
where $|\cdot|$ is the Frobenius norm. The new iterate is $Z^{(m, k+1)}_{t_i} = \mathcal{N}_Z(t_i, X^{(m)}_{t_i}, \Ahat^{\phi, (m)}_{t_i}; \psi)$.

\subsubsection{Coupled systems}
\label{sec:method-coupled}

In a fully coupled system, the forward equation depends on the unknown $Y$ or $Z$. We therefore simulate the forward paths with the current networks $\mathcal{N}_Y$ and $\mathcal{N}_Z$, update the networks by Picard iteration along these paths, and repeat. This outer iteration is similar to the Markovian iteration of~\cite{bender2008time} and the outer iteration of~\cite{antunes2025deep}.

At outer iteration $\ell = 1, \dots, L$, we simulate new paths of $F$ and compute the filter and the innovation increments as in Section~\ref{sec:method-uncoupled}. We then simulate the forward paths by the Euler--Maruyama scheme, with $\mathcal{N}_Y$ and $\mathcal{N}_Z$ from the previous outer iteration,
\begin{equation}
  \label{eq:coupled-forward}
  \begin{aligned}
    X^{(m)}_{t_{i+1}} = X^{(m)}_{t_i} &+ \mu\big(t_i, X^{(m)}_{t_i}, \Ahat^{\phi, (m)}_{t_i}, Y^{(m)}_{t_i}, Z^{(m)}_{t_i}\big) \, \Delta t 
    + \sigma\big(t_i, X^{(m)}_{t_i}, \Ahat^{\phi, (m)}_{t_i}, Y^{(m)}_{t_i}, Z^{(m)}_{t_i}\big) \, \Delta \What^{(m)}_i ,
  \end{aligned}
\end{equation}
where $Y^{(m)}_{t_i} = \mathcal{N}_Y(t_i, X^{(m)}_{t_i}, \Ahat^{\phi, (m)}_{t_i}; \theta)$ and $Z^{(m)}_{t_i} = \mathcal{N}_Z(t_i, X^{(m)}_{t_i}, \Ahat^{\phi, (m)}_{t_i}; \psi)$. At $\ell = 1$, $\mathcal{N}_Y$ and $\mathcal{N}_Z$ have their initial parameters. With these forward paths fixed, we update the networks by the Picard iteration of Section~\ref{sec:method-uncoupled}.

\section{Optimal execution}
\label{sec:execution}

In this section, we present the first test problem. A trader holds inventory in $d$ assets and trades over a finite time horizon. The drift of the prices is a latent factor. The trader seeks a trading strategy that maximizes expected terminal wealth, with a penalty on the inventory left at the end of the horizon. We formulate the problem, characterize the optimal strategy by a forward-backward system for a general latent factor, and solve this system semi-explicitly for Ornstein--Uhlenbeck and Markov chain factors. Proofs may be found in Appendix~\ref{app:execution}.

\subsection{Model}

We assume the trader executes orders continuously at a rate $\nu = (\nu_t)_{t \in [0,T]}$, $\nu_t \in \R^d$, which they control. The resulting inventory is denoted by $q^\nu = (q^\nu_t)_{t \in [0,T]}$ with initial value $q_0 \in \R^d$, so that
\begin{equation}
  \label{eq:inventory-equation}
  q^\nu_t = q_0 + \int_0^t \nu_u \, du.
\end{equation}

Trading has temporary and permanent price impacts, as in~\cite{almgren2001optimal}, see also \cite{cartea2015algorithmic}. We define $\R^d$-valued processes $S^\nu = (S^\nu_t)_{t \in [0,T]}$ and $F = (F_t)_{t \in [0,T]}$ to model the asset prices with and without the permanent price impact, respectively. The process $F$ satisfies
\begin{equation}
  \label{eq:fund-price}
  dF_t = A_t \, dt + \eta \, dW_t ,
\end{equation}
where $W$ is a $d$-dimensional Brownian motion, $\eta \in \R^{d \times d}$ is an invertible volatility matrix (bounded above and below away from zero), and $A = (A_t)_{t \in [0,T]}$, $A_t \in \R^d$, is the latent factor. The impacted price process $S^\nu$ is written as
\begin{equation}
  \label{eq:impacted-price}
  S^\nu_t = F_t + b \int_0^t \nu_u \, du ,
\end{equation}
where $b \in \R^{d\times d}$ is the permanent move in asset price per share traded. As the trader knows their own trading rate, from observed prices, the trader may also observe the unaffected prices $F$ but not the latent factor $A$. The rate $\nu$ must therefore be $\Ffil$-adapted, and admissible controls are as in Section~\ref{sec:method-problem}.

When buying or selling an asset, the trader incurs a temporary impact that affects the price at which the order is executed. We denote the execution price by $\widehat{S}^\nu = (\widehat{S}^\nu_t)_{t \in [0,T]}$ and, for simplicity, assume a linear price impact model (we could easily extend to transient price impact models)
\begin{equation}
  \label{eq:execution-price}
  \widehat{S}^\nu_t = S^\nu_t + a \,\nu_t ,
\end{equation}
where $a \in \R^{d \times d}$ is the temporary move in asset price per unit of trading rate. The trader's cash process, i.e., the accumulated funds from trading for a given strategy $\nu$ plus initial cash $X_0$, is denoted by $X^\nu = (X^\nu_t)_{t \in [0,T]}$, $X^\nu_t \in \R$ and it may be written as
\begin{equation}
  \label{eq:cash}
  X^\nu_t = X_0 - \int_0^t (\widehat{S}^\nu_u)\T \nu_u \, du .
\end{equation}
The trader seeks to maximize the objective
\begin{equation}
  \label{eq:criterion}
  J[\nu] = \E\!\left[ X^\nu_T + (q^\nu_T)\T \big( S^\nu_T - \alpha \, q^\nu_T \big) \right]
\end{equation}
over $\nu \in \mathcal{A}$. The first term is the cash accumulated by $T$ and the second is the value of liquidating $q_T$ at price $S_T - \alpha q_T$, where $\alpha \in \R^{d \times d}$ is the terminal penalty parameter.

\subsection{Forward-backward system}

The next result characterizes the optimal strategy by a forward-backward system, for any square-integrable latent factor.

\begin{proposition}[Forward-backward system]
  \label{prop:foc}
  Let $a$ be symmetric and positive definite, let $\alpha$ and $b$ be symmetric, and let $\Gamma = 2\alpha - b$ be positive semidefinite. Then $\nu^* \in \mathcal{A}$ is optimal if and only if there is an $\Ffil$-adapted, square-integrable process $Z$ such that $(q, \nu^*, Z)$ solves
  \begin{equation}
    \label{eq:fbsde}
    \left\{
    \begin{aligned}
      dq_t &= \nu^*_t \, dt , \qquad q_0 \text{ given} , \\[2pt]
      -d\nu^*_t &= (2a)^{-1} \Ahat_t \, dt - Z_t \, d\widehat{W}_t , \\[2pt]
      \nu^*_T &= - (2a)^{-1} \Gamma \, q_T ,
    \end{aligned}
    \right.
  \end{equation}
  where $\Ahat_t = \E[A_t \mid \F_t]$ is the filter and $\widehat{W}$ the innovation process~\eqref{eq:innovation}.
\end{proposition}
\begin{proof}  
See Appendix \ref{app:derivation}.
\end{proof}

The system~\eqref{eq:fbsde} is of the form~\eqref{eq:generic-fbsde} with the inventory $q$ as forward state and $Y = \nu^*$. The forward equation depends on $\nu^*$, so the system is coupled. The driver depends on neither $\nu^*$ nor $Z$, so a single Picard iteration is sufficient in each outer iteration. $Z$ does not appear in the optimal rate either, so it is not computed.

\subsection{Ornstein--Uhlenbeck factor and semi-explicit solution}

We now take the latent factor to be a $d$-dimensional Ornstein--Uhlenbeck process,
\begin{equation}
  \label{eq:ou}
  dA_t = - \kappa A_t \, dt + \eta_A \, dB_t , \qquad A_0 \sim \mathcal{N}(0, \Sigma_0) ,
\end{equation}
where $\kappa \in \R^{d \times d}$ is the matrix of mean-reversion rates, $\eta_A \in \R^{d \times d}$ is the volatility matrix of the factor, and $B$ is a $d$-dimensional Brownian motion independent of $W$. The filter is the Kalman--Bucy filter (see, e.g., ~\cite{liptser2001statistics}),
\begin{equation}
  \label{eq:kalman}
  d\Ahat_t = - \kappa \Ahat_t \, dt + \sigma_A(t) \, d\widehat{W}_t , \qquad \sigma_A(t) = \Sigma_t \eta^{-\top} , \qquad \Ahat_0 = 0 ,
\end{equation}
where the conditional covariance $\Sigma_t = \E[(A_t - \Ahat_t)(A_t - \Ahat_t)\T \mid \F_t]$ is deterministic and solves the Riccati equation
\begin{equation}
  \label{eq:riccati-sigma}
  \dot\Sigma_t = - \kappa \Sigma_t - \Sigma_t \kappa\T + \eta_A \eta_A\T - \Sigma_t (\eta \eta\T)^{-1} \Sigma_t
\end{equation}
with initial value $\Sigma_0$. The next result gives the optimal rate for this factor in semi-explicit form.

\begin{proposition}[Semi-explicit solution]
  \label{prop:ou}
  Let the assumptions of Proposition~\ref{prop:foc} hold with $\Gamma$ positive definite. Then the optimal rate is
  \begin{equation}
    \label{eq:optimal-rate}
    \nu^*_t = (2a)^{-1} \big( R(t) \, \Ahat_t + P(t) \, q_t \big) ,
  \end{equation}
  where
  \begin{equation}
    \label{eq:P-R}
    P(t) = - \big( \Gamma^{-1} + (T - t)(2a)^{-1} \big)^{-1} , \qquad
    R(t) = h(t)^{-1} \int_t^T h(u) \, e^{-\kappa (u - t)} \, du ,
  \end{equation}
  and $h(t) = 2a \, \Gamma^{-1} + (T - t) \, I$.
\end{proposition}
\begin{proof}
    See Appendix \ref{app:ou}.
\end{proof}

\subsection{Markov chain factor}
\label{sec:markov}

Next, we consider a latent factor given by a two-state hidden Markov model for each asset, similar to the latent alpha model of~\cite{casgrain2019trading}. Specifically, we set
\begin{equation}
  \label{eq:markov}
  A^i_t = \Theta^i_t , \qquad i = 1, \dots, d ,
\end{equation} 
where $\Theta^1, \dots, \Theta^d$ are independent continuous-time Markov chains taking values $\{-\theta, \theta\}$ with switching rate $\lambda/2$ in each direction and prior $\mathbb{P}(\Theta^i_0 = \theta) = 1/2$. We take the price volatility $\eta$ in~\eqref{eq:fund-price} to be diagonal. The filter is $\Ahat^i_t = \theta \, (2 p^i_t - 1)$, where $p^i_t = \mathbb{P}(\Theta^i_t = \theta \mid \F_t)$ is the Wonham filter~\citep{wonham1964some}, and satisfies
\begin{equation}
  \label{eq:wonham}
  dp^i_t = \tfrac{\lambda}{2} \big( 1 - 2 p^i_t \big) dt + 2 \theta \, p^i_t (1 - p^i_t) \, \eta_{ii}^{-1} \, d\widehat{W}^i_t , \qquad p^i_0 = \tfrac{1}{2} .
\end{equation}
Unlike the Kalman--Bucy filter, the Wonham filter is a nonlinear function of the observed path. The next result gives the optimal rate for this factor.

\begin{proposition}[Markov chain solution]
  \label{prop:markov}
  Let the assumptions of Proposition~\ref{prop:foc} hold with $\Gamma$ positive definite. Then the optimal rate is~\eqref{eq:optimal-rate}, with $P$ as in~\eqref{eq:P-R} and
  \begin{equation*}
    R(t) = h(t)^{-1} \int_t^T h(u) \, e^{-\lambda (u - t)} \, du .
  \end{equation*}
\end{proposition}
\begin{proof}
    See Appendix \ref{app:markov}.
\end{proof}

\section{Portfolio selection}
\label{sec:portfolio}

In this section, we present the second test problem. An investor allocates wealth among $d$ risky assets and a riskless asset over a finite time horizon. The expected returns of the risky assets are a latent factor, and the investor seeks to maximize the expected utility of terminal wealth. This is the problem setting of~\cite{brendle2006portfolio}, who employs filtering theory to reformulate the problem under full information and characterizes the value function through the associated Hamilton--Jacobi--Bellman (HJB) equation. Exploiting the homogeneity of power utility and the linear-Gaussian structure of the filtering dynamics, ~\cite{brendle2006portfolio} obtains a semi-explicit solution to the HJB equation, from which the optimal portfolio is recovered. In contrast, we characterize the optimal portfolio through an FBSDE using the martingale optimality principle and employ our deep learning method to approximate its solution. Unlike in the execution problem, the resulting FBSDE system here is uncoupled and, moreover, the optimal control depends on $Z$ rather than $Y$. Proofs may be found in Appendix~\ref{app:portfolio}.

\subsection{Model}

Without loss of generality, we take the interest rate to be zero (see, ~\cite{brendle2006portfolio}), so that the riskless asset has constant price.

We denote the prices of the risky assets by $S^i$, $i = 1, \dots, d$.
We denote by $F = (F_t)_{t \in [0,T]}$, $F_t \in \R^d$, the cumulative returns, and therefore $dF^i_t = dS^i_t / S^i_t$. The returns satisfy the SDE
\begin{equation}
  \label{eq:returns}
  dF_t = A_t \, dt + \eta \, dW_t ,
\end{equation}
where $W$ is a $d$-dimensional Brownian motion, $\eta \in \R^{d \times d}$ is an invertible volatility matrix (bounded above and below by a positive constant), and $A = (A_t)_{t \in [0,T]}$, $A_t \in \R^d$, is the latent factor, the vector of expected returns.

We take the latent factor to be an Ornstein--Uhlenbeck process,
\begin{equation}
  \label{eq:ou-portfolio}
  dA_t = - \kappa \big( A_t - \bar{A} \big) dt + \eta_A \, dB_t , \qquad A_0 \sim \mathcal{N}(\bar{A}, \Sigma_0) ,
\end{equation}
where $\bar{A} \in \R^d$ is the long-run mean, $\kappa \in \R^{d \times d}$ is the matrix of mean-reversion rates, $\eta_A \in \R^{d \times d}$ is the volatility matrix of the factor, and $\Sigma_0$ is the covariance of $A_0$. The Brownian motion $B$ is $d$-dimensional and is correlated to $W$ with correlation $\rho$, i.e.,  $\langle W, B \rangle_t = \rho \, t$ for a matrix $\rho \in \R^{d \times d}$. Through $\rho$, the noise in the returns is correlated with the noise in the latent factor.

The investor holds the fraction $\pi^i_t$ of wealth in risky asset $i$ and the remainder in the riskless asset. We write $\pi = (\pi_t)_{t \in [0,T]}$, $\pi_t \in \R^d$. The investor observes the returns $F$ but not the latent factor $A$. The investment portfolio must be $\Ffil$-adapted, and admissible controls are as in Section~\ref{sec:method-problem}. As interest rates are zero, the cumulative wealth process $X^\pi = (X^\pi_t)_{t \in [0,T]}$, $X^\pi_t \in \R$, satisfies
\begin{equation}
  \label{eq:wealth}
  dX^\pi_t = X^\pi_t \, \pi_t\T dF_t , \qquad X^\pi_0 = X_0 > 0 ,
\end{equation}
where $X_0$ is the initial wealth. The investor seeks to maximize the objective
\begin{equation}
  \label{eq:criterion-portfolio}
  J[\pi] = \E\big[ U(X^\pi_T) \big] , \qquad U(x) = -x^\gamma , \quad \gamma < 0 ,
\end{equation}
over $\pi \in \mathcal{A}$, where $U$ is the power utility with relative risk aversion $1 - \gamma$.

\subsection{Forward-backward system}

The covariance rate of the returns is $\Sigma_S = \eta \eta\T$, and the covariance rate between the returns and the latent factor is $\Sigma_{SA} = \eta \rho \eta_A\T$, so that $\langle F, A \rangle_t = \Sigma_{SA} \, t$. We denote by $\Sigma_t = \E[(A_t - \Ahat_t)(A_t - \Ahat_t)\T \mid \F_t]$ the conditional covariance of the latent factor and write $H_t = \Sigma_t + \Sigma_{SA}$. The filter is the Kalman--Bucy filter with correlated noise~\cite[equations (18) and (19)]{brendle2006portfolio},
\begin{equation}
  \label{eq:filter-innovation-portfolio}
  d\Ahat_t = - \kappa \big( \Ahat_t - \bar{A} \big) dt + \sigma_A(t) \, d\widehat{W}_t , \qquad
  \sigma_A(t) = H_t\T \Sigma_S^{-1} \eta , \qquad \Ahat_0 = \bar{A} ,
\end{equation}
where $\Sigma_t$ is deterministic and solves
\begin{equation}
  \label{eq:riccati-portfolio}
  \dot\Sigma_t = \eta_A \eta_A\T - \kappa \Sigma_t - \Sigma_t \kappa\T - H_t\T \Sigma_S^{-1} H_t
\end{equation}
with initial value $\Sigma_0$.

The next result follows from the martingale optimality principle and gives the optimal fractions in terms of the solution of a forward-backward system.

\begin{proposition}[Forward-backward system]
  \label{prop:portfolio-fbsde}
  Let $c = \gamma / (1 - \gamma)$, and let $(Y, Z)$, with $Y_t \in \R$ and $Z_t \in \R^{1 \times d}$, solve
  \begin{equation}
    \label{eq:portfolio-fbsde}
    \left\{
    \begin{aligned}
      d\Ahat_t &= - \kappa \big( \Ahat_t - \bar{A} \big) dt + \sigma_A(t) \, d\widehat{W}_t , \qquad \Ahat_0 = \bar{A} , \\[2pt]
      -dY_t &= \Big( \tfrac{1}{2} |Z_t|^2 + \tfrac{c}{2} \big| \eta^{-1} \Ahat_t + Z_t\T \big|^2 \Big) dt - Z_t \, d\widehat{W}_t , \\[2pt]
      Y_T &= 0 .
    \end{aligned}
    \right.
  \end{equation}
  Suppose that the candidate optimal portfolio $\pi^*$ given below belongs to $\mathcal A$ and that, for every $\pi\in\mathcal A$, the process
    \[
        \mathcal{M}_t^\pi := -(X_t^\pi)^\gamma e^{Y_t}
    \]
    is of class $(D)$, i.e., the family $\{\mathcal{M}_\tau^\pi:\tau\in\mathcal T_{[0,T]}\}$ is uniformly integrable, where $\mathcal T_{[0,T]}$ denotes the set of  $\mathbb F$-stopping times taking values in $[0,T]$. Then the optimal portfolio allocations are
  \begin{equation}
    \label{eq:fraction-from-z}
    \pi^*_t = \frac{1}{1 - \gamma} \Big( \Sigma_S^{-1} \Ahat_t + \eta^{-1\top} Z_t\T \Big)
  \end{equation}
  and the optimal value is $J[\pi^*] = -X_0^\gamma \,e^{Y_0}$.
\end{proposition}
\begin{proof}
    See Appendix \ref{app:portfolio}.
\end{proof}

As the driver in \eqref{eq:portfolio-fbsde} has quadratic growth in \(Z\), standard convergence results for Picard iteration with globally Lipschitz drivers do not directly apply. Nevertheless, the numerical results in Section \ref{sec:results-portfolio}  illustrate the effectiveness of the iteration in the setting considered here. Further, the system~\eqref{eq:portfolio-fbsde} is of the form~\eqref{eq:generic-fbsde}, with the filter as the only forward process. The forward equation does not depend on $(Y, Z)$, so the system is uncoupled, and no outer iteration is needed. The driver and the optimal fractions depend on $Z$, so $Z$ is computed as in Section~\ref{sec:method-z}.

\subsection{Semi-explicit solution}

The next result, due to \cite{brendle2006portfolio} (equations (23)--(25) but in our notation), gives the solution of~\eqref{eq:portfolio-fbsde} in semi-explicit form.

\begin{proposition}[\cite{brendle2006portfolio}]
  \label{prop:brendle}
  Let $Q_t = H_t\T \Sigma_S^{-1} H_t$, and let a symmetric $G_2(t) \in \R^{d \times d}$, $G_1(t) \in \R^d$, and $G_0(t) \in \R$ solve
  \begin{subequations}
  \label{eq:brendle-odes}
  \begin{align}
      \dot G_2 &= - \tfrac{2}{1 - \gamma} \, G_2 Q_t G_2 + \kappa\T G_2 + G_2 \kappa - c \big( \Sigma_S^{-1} H_t G_2 + G_2 H_t\T \Sigma_S^{-1} \big) - \tfrac{c}{2} \Sigma_S^{-1} , \\[2pt]
      \dot G_1 &= - \tfrac{2}{1 - \gamma} \, G_2 Q_t G_1 + \kappa\T G_1 - c \, \Sigma_S^{-1} H_t G_1 - 2 G_2 \kappa \bar{A} , \\[2pt]
      \dot G_0 &= - \tfrac{1}{2(1 - \gamma)} \, G_1\T Q_t G_1 - \operatorname{tr}\big( Q_t G_2 \big) - G_1\T \kappa \bar{A} ,
  \end{align}%
  \end{subequations}%
  on $[0,T]$, with $G_2(T) = 0$, $G_1(T) = 0$, and $G_0(T) = 0$. Then $Y_t = \Ahat_t\T G_2(t) \Ahat_t + G_1(t)\T \Ahat_t + G_0(t)$, and the optimal fractions are
  \begin{equation}
    \label{eq:optimal-fractions}
    \pi^*_t = \frac{1}{1 - \gamma} \, \Sigma_S^{-1} \Big( \Ahat_t + H_t \big( 2 G_2(t) \Ahat_t + G_1(t) \big) \Big) .
  \end{equation}
\end{proposition}

\section{Numerical results}
\label{sec:results}

In this section, we test the method on the examples of Sections~\ref{sec:execution} and~\ref{sec:portfolio}, for $d = 1$, $5$, $10$, $20$, and $50$.

\subsection{Setup}
\label{sec:results-setup}

We apply our method to each example with the parameters and training configuration recorded in Appendix~\ref{app:results} in Tables~\ref{tab:parameters} and~\ref{tab:settings}.
In the Ornstein--Uhlenbeck factor examples, the mean-reversion matrix $\kappa$ and the volatility matrix $\eta_A$ have nonzero off-diagonal entries, so the problem does not separate into $d$ one-dimensional problems. We take $T = 1$ and $N = 100$ time steps and report the errors on $20{,}000$ test paths, averaged over ten seeds.

We denote by $u^\theta$ the learned control and by $u^*$ the optimal control. The control is the rate $\nu$ in the execution example and the fractions $\pi$ in the portfolio example. The learned rate is the output of $\mathcal{N}_Y$ and the learned fractions are given by~\eqref{eq:fraction-from-z} with the learned filter and $\mathcal{N}_Z$. The learned and the optimal control are evaluated on the same test paths of $F$. The learned control is run with the learned filter and the optimal control with the exact filter, and each generates its own state path. We report the relative errors of the control and of the filter, and the relative value loss,
\begin{equation}
  \label{eq:errors}
  \varepsilon_u = \frac{\| u^\theta - u^* \|}{\| u^* \|} , \qquad
  \varepsilon_A = \frac{\| \Ahat^\phi - \Ahat \|}{\| \Ahat \|} , \qquad \text{and} \qquad
  \delta_J = \frac{J[u^*] - J[u^\theta]}{|J[u^*]|} ,
\end{equation}
where $\|x\|$ is the root mean square of $x^{(m)}_{t_i}$ over the test paths and the grid times. In the execution example, $J$ excludes the constant $C$ of Lemma~\ref{lem:reduction}.

To separate the error of the filter from that of the solver, we also run deep Picard iteration with the exact filter in place of the learned one. The exact filter for the Ornstein--Uhlenbeck case is the Kalman--Bucy filter and for the Markov chain is the Wonham filter. These are computed on the grid using the Euler--Maruyama scheme. For the Wonham filter, we apply the scheme to the logarithm of the unnormalized filter, as in~\cite{casgrain2019trading}.

\subsection{Optimal execution with an Ornstein--Uhlenbeck factor}
\label{sec:results-execution}

\begin{figure}[H]
  \centering
  \includegraphics[width=0.9\textwidth]{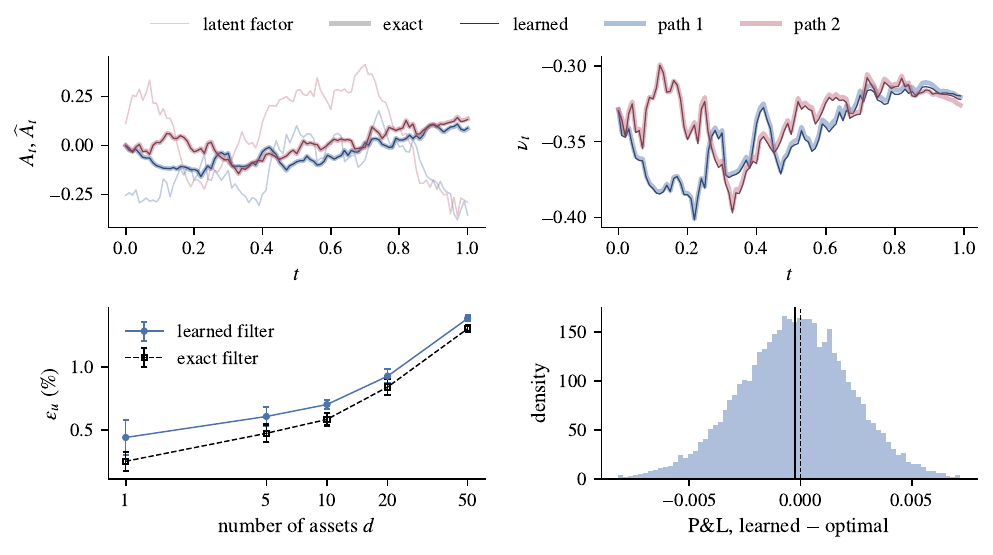}
  \caption{Results in the execution example. Top: the first component of the latent factor with the learned and exact filters (left), and the learned and optimal trading rates (right), along two test paths with $d = 10$. Bottom left: the control error $\varepsilon_u$ against $d$, for the learned and the exact filter; error bars show one standard deviation over ten seeds. Bottom right: histogram over the test paths of the profit and loss (P\&L) of the learned strategy minus that of the optimal strategy, with $d = 10$. The P\&L is $X_T + q_T\T S_T$, before the terminal liquidation penalty. The solid line marks the mean and the dashed line zero.}
  \label{fig:execution}
\end{figure}

Figure~\ref{fig:execution} illustrates the pathwise performance of the method for $d=10$ along two out-of-sample realizations of the underlying stochastic processes. For each realization, we plot the time evolution of the first component of the learned filter and the corresponding learned trading rate, together with their exact counterparts. 

This comparison illustrates the ability of the method to track changes in the conditional estimate of the latent factor and translate these changes into appropriate adjustments in the trading strategy. The accompanying
histogram provides a distributional assessment of the approximation error across test paths. The results seem to indicate there is little difference in the resulting P\&Ls. From the figure, the learned filter and the learned trading rate are visually indistinguishable from the exact filter and the optimal rate, respectively.

\begin{table}[H]
  \centering
  \caption{Errors  and the relative value loss $\delta_J$ in the execution example, in percent $(\%)$, with the learned and with the exact filter. Each entry is the mean $\pm$ standard deviation over ten seeds. The loss $\delta_J$ is estimated on the test paths, and its values near zero are within the error of this estimate.}
  \label{tab:execution}
  \small\begin{tabular}{
  l
  S[table-format=1.2(2)]
  S[table-format=1.2(1)]
  S[table-format=2.1(2)]
  S[table-format=2.1(2)]
  S[table-format=1.2(2)]
}
\toprule
\toprule
 & \multicolumn{2}{c}{$\varepsilon_u$} & \multicolumn{2}{c}{$\delta_J \times 10^3$} & \multicolumn{1}{c}{$\varepsilon_A$} \\
\cmidrule(lr){2-3} \cmidrule(lr){4-5} \cmidrule(lr){6-6}
$d$ & {learned} & {exact} & {learned} & {exact} & {learned} \\
\midrule
1 & 0.44(14) & 0.25(8) & 0.6(16) & 1.2(15) & 1.52(41) \\
5 & 0.61(8) & 0.47(7) & 2.3(21) & 1.7(15) & 2.34(10) \\
10 & 0.70(4) & 0.58(5) & 3.2(6) & 2.8(14) & 2.79(6) \\
20 & 0.93(5) & 0.84(6) & 6.5(8) & 5.4(10) & 3.30(5) \\
50 & 1.39(2) & 1.31(3) & 14.1(7) & 12.6(10) & 3.98(4) \\
\bottomrule\bottomrule
\end{tabular}

\end{table}
Table~\ref{tab:execution} reports the error metrics in \eqref{eq:errors}. As $d$ grows from $1$ to $50$, $\varepsilon_u$ increases only modestly, from $0.4\%$ to $1.4\%$, while $\delta_J$ remains below $0.02\%$, demonstrating the robustness of the method across the dimensions considered. The small discrepancy in the objective criterion, despite the larger relative error in the trading rate, is consistent with the second-order sensitivity of the objective to perturbations around the optimal control. With the exact filter, $\varepsilon_u$ grows from $0.25\%$ to $1.3\%$. Thus, for $d \geq 5$, the FBSDE solver appears to be the dominant source of control error, with the approximation of the filter having relatively little additional impact on the quality of the learned strategy. This suggests that further improvements in accuracy at higher dimensions may be achieved primarily by refining the FBSDE solver rather than the filter approximation.

\begin{wrapfigure}{r}{0.5\textwidth}
  \centering
  \includegraphics[width=0.5\textwidth]{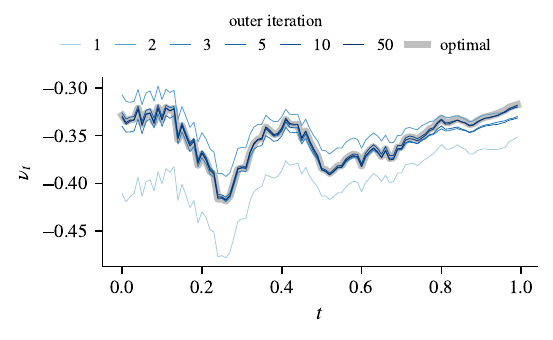}
  \caption{Pathwise convergence of the learned trading rate (first component only) in the optimal execution problem with an OU factor and $d=10$ at outer iteration 1, 2, 3, 5, 10, and 50.}
  \label{fig:iterations-ou}
\end{wrapfigure}
The optimal rate~\eqref{eq:optimal-rate} is $(2a)^{-1}$ times the sum of a filter term $R(t) \Ahat_t$ and an inventory term $P(t) q_t$. The filter term is small, about $12\%$ of the inventory term in the norm~\eqref{eq:errors} for every $d$. An error in the filter therefore has little effect on the rate. Appendix~\ref{app:results} shows the errors over time and over the iterations, and the root mean square errors.

To illustrate the pathwise convergence of the outer iteration, Figure~\ref{fig:iterations-ou} shows the first component of the learned trading rate along a representative test path with $d=10$, for selected outer iterations. The learned trading rate progressively approaches the optimal rate, with much of the improvement occurring during the first few iterations. This illustrates how the outer iteration resolves the coupling between the forward inventory process and the backward process that characterizes the optimal trading rate.

\subsection{Optimal execution with a Markov chain factor}
\label{sec:results-execution-markov}

\begin{figure}[H]
  \centering
  \includegraphics[width=0.9\textwidth]{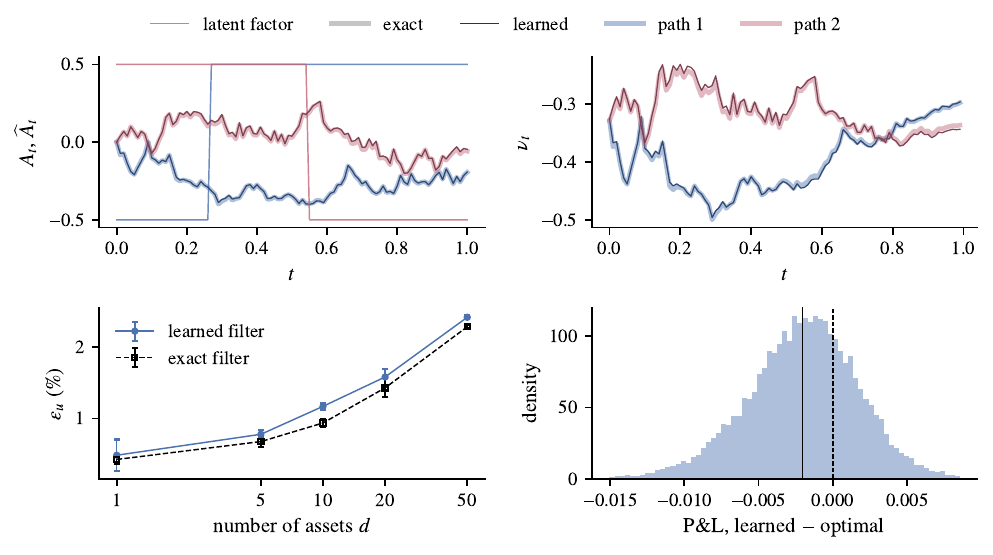}
  \caption{Results in the execution example with a Markov chain factor, in the layout of Figure~\ref{fig:execution}.}
  \label{fig:markov}
\end{figure}

Figure~\ref{fig:markov} illustrates the pathwise performance of the method for $d = 10$ along two out-of-sample realizations. For each realization, we plot the first component of the learned filter and the corresponding learned trading rate, together with their exact counterparts. 

\begin{table}[H]
  \centering
  \caption{Errors and the relative value loss $\delta_J$ in the execution example with a Markov chain factor, in percent, with the learned and with the exact filter. Each entry is the mean $\pm$ standard deviation over ten seeds. The loss $\delta_J$ is estimated on the test paths, and its values near zero are within the error of this estimate.}
  \label{tab:markov}
  \small\begin{tabular}{
  l
  S[table-format=1.2(2)]
  S[table-format=1.2(2)]
  S[table-format=2.1(2)]
  S[table-format=2.1(2)]
  S[table-format=1.2(2)]
}
\toprule
\toprule
 & \multicolumn{2}{c}{$\varepsilon_u$} & \multicolumn{2}{c}{$\delta_J \times 10^3$} & \multicolumn{1}{c}{$\varepsilon_A$} \\
\cmidrule(lr){2-3} \cmidrule(lr){4-5} \cmidrule(lr){6-6}
$d$ & {learned} & {exact} & {learned} & {exact} & {learned} \\
\midrule
1 & 0.49(22) & 0.43(7) & 2.7(24) & 1.3(18) & 1.06(21) \\
5 & 0.78(6) & 0.68(8) & 6.0(13) & 3.7(10) & 2.07(6) \\
10 & 1.17(5) & 0.94(6) & 11.8(29) & 7.8(16) & 3.33(11) \\
20 & 1.58(11) & 1.43(13) & 20.3(36) & 16.5(33) & 3.94(26) \\
50 & 2.41(3) & 2.28(2) & 45.3(17) & 40.0(15) & 4.61(9) \\
\bottomrule\bottomrule
\end{tabular}

\end{table}
Table~\ref{tab:markov} reports the errors. As $d$ grows from $1$ to $50$, $\varepsilon_u$ grows from $0.5\%$ to $2.4\%$, while $\delta_J$ remains below $0.05\%$. With the exact filter, $\varepsilon_u$ grows from $0.4\%$ to $2.3\%$, so most of the control error comes from the solver, as in the Ornstein--Uhlenbeck example. The filter error grows from $1.1\%$ to $4.6\%$, close to the Ornstein--Uhlenbeck example, even though the Wonham filter is nonlinear.

\begin{wrapfigure}{r}{0.5\textwidth}
  \centering
  \includegraphics[width=0.5\textwidth]{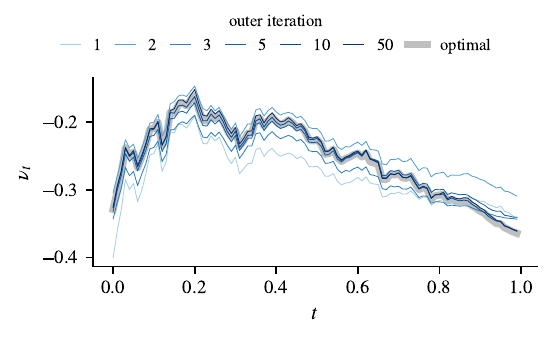}
  \caption{Pathwise convergence of the learned trading rate (first component only) in the optimal execution problem with a Markov chain factor and $d=10$ at outer iteration 1, 2, 3, 5, 10, and 50.}
  \label{fig:iterations-markov}
\end{wrapfigure}
Figure~\ref{fig:iterations-markov} shows the first component of the learned trading rate along a test path with $d = 10$ after selected outer iterations. As in the Ornstein--Uhlenbeck example, most of the improvement occurs in the first few iterations.

Learning the nonlinear filter to an accuracy similar to that of the Ornstein--Uhlenbeck example requires more optimization steps at $d=20$ and $d=50$, and a wider network at $d=50$. Appendix~\ref{app:results} gives the training configuration.

\subsection{Portfolio selection}
\label{sec:results-portfolio}

\begin{figure}[H]
  \centering
  \includegraphics[width=0.9\textwidth]{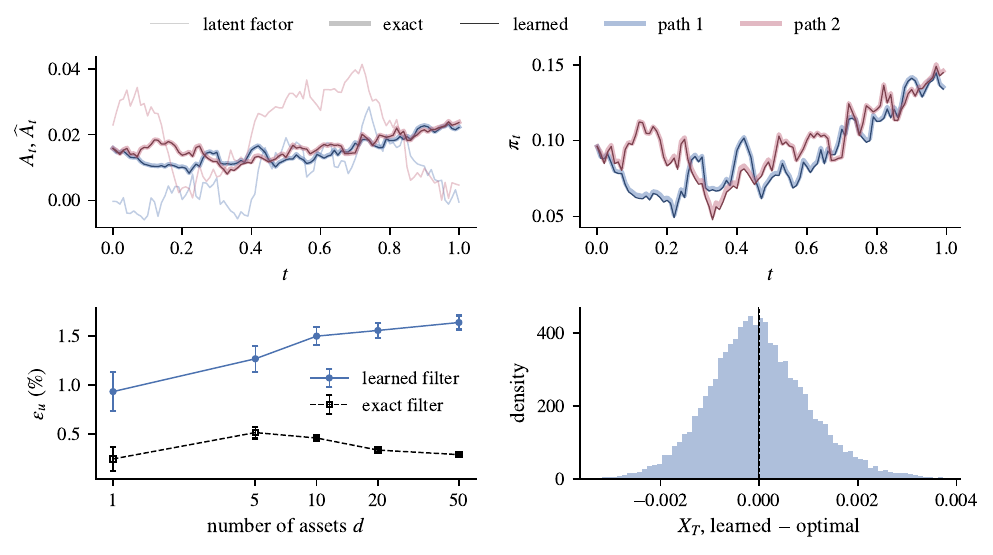}
  \caption{Results in the portfolio example, in the layout of Figure~\ref{fig:execution}. The top right panel shows the portfolio fractions, and the bottom right panel the terminal wealth $X_T$ of the learned strategy minus that of the optimal strategy.}
  \label{fig:portfolio}
\end{figure}

Figure~\ref{fig:portfolio} illustrates the pathwise performance of the method for $d=10$ along two out-of-sample realizations of the underlying stochastic processes. For each realization, we plot the time evolution of the first component of the learned filter and the corresponding fraction of wealth invested in the first risky asset, together with their exact counterparts. The learned filter and portfolio fractions closely track the exact filter and optimal fractions, respectively, illustrating the ability of the method to adapt portfolio allocations to changes in the conditional estimates of expected returns. The accompanying histogram provides the distribution  of the approximation error across test paths.

Table~\ref{tab:portfolio} reports the error metrics in~\eqref{eq:errors}. As $d$ grows from $1$ to $50$, $\varepsilon_u$ increases only modestly, from $0.9\%$ to $1.6\%$, while $\delta_J$ remains below $0.003\%$. These results demonstrate the robustness of the method across the dimensions considered and, in particular, that the small discrepancies in portfolio allocations have a negligible impact on the expected utility of terminal wealth. When the exact filter is used, $\varepsilon_u$ remains below $0.6\%$ across all dimensions, indicating that the FBSDE solver maintains a high degree of accuracy even in higher-dimensional settings. When the learned filter is used, $\varepsilon_u$ is close to the filter error $\varepsilon_A$ for every $d$. In contrast to the execution example, these results suggest that the filter approximation, rather than the FBSDE solver, is the dominant source of control error. This highlights the problem-dependent nature of the propagation of filtering errors into the learned controls and suggests that, for the portfolio optimization problem, further improvements in accuracy are more likely to be achieved by refining the filter approximation.
\begin{table}[H]
  \centering
  \caption{Errors and the relative value loss $\delta_J$ in the portfolio example, in percent, with the learned and with the exact filter. Each entry is the mean $\pm$ standard deviation over ten seeds. The loss $\delta_J$ is estimated on the test paths, and its values near zero, including the negative ones, are within the error of this estimate.}
  \label{tab:portfolio}
  \small\begin{tabular}{
  l
  S[table-format=1.3(3)]
  S[table-format=1.3(3)]
  S[table-format=1.2(3)]
  S[table-format=-1.2(2)]
  S[table-format=1.2(2)]
}
\toprule
\toprule
 & \multicolumn{2}{c}{$\varepsilon_u$} & \multicolumn{2}{c}{$\delta_J \times 10^3$} & \multicolumn{1}{c}{$\varepsilon_A$} \\
\cmidrule(lr){2-3} \cmidrule(lr){4-5} \cmidrule(lr){6-6}
$d$ & {learned} & {exact} & {learned} & {exact} & {learned} \\
\midrule
1 & 0.933(198) & 0.245(123) & 0.30(81) & -0.16(25) & 0.85(17) \\
5 & 1.268(130) & 0.515(60) & 1.51(99) & 0.35(35) & 1.19(13) \\
10 & 1.499(92) & 0.459(12) & 1.81(196) & 0.49(17) & 1.45(12) \\
20 & 1.557(75) & 0.336(20) & 0.78(180) & -0.01(27) & 1.56(8) \\
50 & 1.638(71) & 0.290(17) & 0.80(225) & 0.31(25) & 1.61(7) \\
\bottomrule\bottomrule
\end{tabular}

\end{table}

The optimal fractions in~\eqref{eq:fraction-from-z} are the sum of the myopic demand $(1-\gamma)^{-1}\Sigma_S^{-1}\widehat A_t$ and
the intertemporal hedging demand $(1-\gamma)^{-1}\eta^{-\top}Z_t^\top$.
The latter is relatively small, approximately 7\% of the myopic demand in the norm \eqref{eq:errors} with $d=1$ and 0.7\% with $d=50$. An error in the solver therefore has little effect on the fractions.

\section{Conclusion}
\label{sec:conclusion}

We proposed a deep learning method for high-dimensional stochastic control with latent factors. A recurrent neural network learns the filter from simulated paths of the latent factor and observations, and deep Picard iteration solves the FBSDE that characterizes the optimal control. In numerical experiments with up to $50$ assets, including optimal execution with both linear (OU) and nonlinear filters (Markov chain) and portfolio selection, the learned strategies are close to optimal, both in terms of the controls themselves and the resulting objective criteria.

Comparisons with the exact filters highlight the problem-dependent nature of the propagation of approximation errors. In the optimal execution problems, the FBSDE solver is generally the dominant source of control error, whereas in portfolio selection the filter approximation plays a more important role. These findings suggest that improvements in the two stages of the method may have quite different benefits depending on the underlying control problem.

Several interesting directions remain open, including problems in which the optimal control depends on the full conditional distribution of the latent factor, problems in which the agent's actions affect the filtering dynamics, and stochastic games in which players have access to different information.

\section*{Acknowledgements}

SJ acknowledges financial support from the Natural Sciences and Engineering Research Council of Canada (NSERC) through grant number RGPIN-2024-04317. BSH acknowledges financial support from NSERC through a Canada Graduate Research Scholarship -- Doctoral (CGRS~D).

\appendix
\section{Derivations for optimal execution}
\label{app:execution}

In this appendix, we prove Propositions~\ref{prop:foc},~\ref{prop:ou}, and~\ref{prop:markov}.

\subsection{First-order condition}
\label{app:derivation}

We first write the objective criterion as an integral of running rewards.

\begin{lemma}
  \label{lem:reduction}
  Let $\alpha$ be symmetric. For every $\nu \in \mathcal{A}$,
  \begin{equation}
    \label{eq:reduced}
    J[\nu] = C + \E\!\left[ \int_0^T
      \Big( - \nu_u\T a \, \nu_u + (q^\nu_u)\T \big( A_u - \Gamma \nu_u \big) \Big) du \right] ,
  \end{equation}
  where $C = X_0 + q_0\T F_0 - q_0\T \alpha \, q_0$ does not depend on the control.
\end{lemma}

\begin{proof}[Proof of Lemma~\ref{lem:reduction}]
  By~\eqref{eq:fund-price} and~\eqref{eq:impacted-price}, $dS^\nu_t = (A_t + b\nu_t) \, dt + \eta \, dW_t$. As $q^\nu$ has finite variation, the product rule gives
  \begin{equation}
    \label{eq:ito-value}
    d\big( (q^\nu_t)\T S^\nu_t \big)
      = \nu_t\T S^\nu_t \, dt + (q^\nu_t)\T \big( A_t + b \nu_t \big) dt
        + (q^\nu_t)\T \eta \, dW_t .
  \end{equation}
  Further, for symmetric $\alpha$, the product rule gives
  \begin{equation}
    \label{eq:ito-penalty}
    d\big( (q^\nu_t)\T \alpha \, q^\nu_t \big) = 2 (q^\nu_t)\T \alpha \, \nu_t \, dt .
  \end{equation}
  Integrating~\eqref{eq:ito-value} and~\eqref{eq:ito-penalty} over $[0,T]$, substituting this and~\eqref{eq:cash} into~\eqref{eq:criterion}, and using that the stochastic integral has zero expectation gives
  \begin{equation*}
    J[\nu] = X_0 + q_0\T F_0 - q_0\T \alpha \, q_0 + \E\!\left[ \int_0^T
      \Big( - \nu_u\T a \, \nu_u + (q^\nu_u)\T A_u + (q^\nu_u)\T b \, \nu_u - 2 (q^\nu_u)\T \alpha \, \nu_u \Big) du \right] ,
  \end{equation*}
  where the terms in $\nu\T S^\nu$ have cancelled. Since $\Gamma = 2\alpha - b$, this is~\eqref{eq:reduced}.
\end{proof}

\begin{proof}[Proof of Proposition~\ref{prop:foc}]
  For a direction $w \in \mathcal{A}$ and $\varepsilon > 0$, we define $\nu^\varepsilon = \nu + \varepsilon w$. The G\^ateaux derivative of $J$ at $\nu$ in the direction $w$ is
  \begin{equation}
    \label{eq:gateaux-def}
    D^w J[\nu] = \lim_{\varepsilon \to 0}
      \frac{J[\nu^\varepsilon] - J[\nu]}{\varepsilon} .
  \end{equation}
  We first show that $J$ is strictly concave. Since $\Gamma$ is symmetric, $d\big( (q^\nu_t)\T \Gamma \, q^\nu_t \big) = 2 (q^\nu_t)\T \Gamma \, \nu_t \, dt$. Integrating over $[0,T]$ gives
  \begin{equation*}
    \int_0^T (q^\nu_u)\T \Gamma \, \nu_u \, du = \tfrac{1}{2} \big( (q^\nu_T)\T \Gamma \, q^\nu_T - q_0\T \Gamma \, q_0 \big) ,
  \end{equation*}
  so the quadratic part of~\eqref{eq:reduced} is $- \E[\int_0^T \nu_u\T a \, \nu_u \, du] - \tfrac{1}{2} \E[(q^\nu_T)\T \Gamma \, q^\nu_T]$. Since $a$ is positive definite and $\Gamma$ positive semidefinite, $J$ is strictly concave. Hence $\nu$ is optimal if and only if $D^w J[\nu] = 0$ for every $w \in \mathcal{A}$.

  Since $q^{\nu^\varepsilon}_t = q^\nu_t + \varepsilon \int_0^t w_u \, du$, substituting into~\eqref{eq:reduced} gives
  \begin{equation*}
    J[\nu^\varepsilon] = J[\nu] + \varepsilon \, \E\!\left[ \int_0^T \Big( - 2 \nu_u\T a \, w_u
      + \Big( \int_0^u w_s \, ds \Big)^{\!\!\top} \big( A_u - \Gamma \nu_u \big)
      - (q^\nu_u)\T \Gamma w_u \Big) du \right] + O(\varepsilon^2) .
  \end{equation*}
  By Fubini's theorem,
  \begin{equation*}
    \int_0^T \Big( \int_0^u w_s \, ds \Big)^{\!\!\top} \big( A_u - \Gamma \nu_u \big) du
      = \int_0^T w_u\T \Big( \int_u^T \big( A_s - \Gamma \nu_s \big) ds \Big) du .
  \end{equation*}
  Letting $\varepsilon \to 0$ and using the symmetry of $a$ and $\Gamma$,
  \begin{equation}
    \label{eq:gateaux}
    D^w J[\nu] = \E\!\left[ \int_0^T
      \Big( - 2 a \nu_u - \Gamma q^\nu_u
        + \int_u^T \big( A_s - \Gamma \nu_s \big) ds \Big)^{\!\!\top} w_u \, du \right] .
  \end{equation}

  Since $w$ is $\Ffil$-adapted, we may replace the factor multiplying $w_u$ in~\eqref{eq:gateaux} by its conditional expectation given $\F_u$. By the tower property, $\E[ A_s \mid \F_u ] = \E[ \Ahat_s \mid \F_u ]$ for $s \ge u$. We define the $\Ffil$-martingale
  \begin{equation}
    \label{eq:M}
    \mathcal{M}_u = \E\!\left[ \int_0^T \big( \Ahat_s - \Gamma \nu_s \big) ds \;\Big|\; \F_u \right] ,
  \end{equation}
  so that
  \begin{equation*}
    D^w J[\nu] = \E\!\left[ \int_0^T
      \Big( - 2 a \nu_u - \Gamma q^\nu_u
        - \int_0^u \big( \Ahat_s - \Gamma \nu_s \big) ds + \mathcal{M}_u \Big)^{\!\!\top} w_u \, du \right] .
  \end{equation*}
  Thus, $D^w J[\nu] = 0$ for every $w \in \mathcal{A}$ if and only if
  \begin{equation}
    \label{eq:star}
    - 2 a \nu_t - \Gamma q_t
      - \int_0^t \big( \Ahat_s - \Gamma \nu_s \big) ds + \mathcal{M}_t = 0 \quad \text{for $dt\otimes d\mathbb P$-a.e.} 
  \end{equation}
  Taking the continuous version of $\nu$, the equality holds for all $t\in[0,T]$, almost surely.

  \emph{Necessity.} Suppose that $\nu$ is optimal, so that~\eqref{eq:star} holds. At $t = T$,~\eqref{eq:M} gives $\mathcal{M}_T = \int_0^T (\Ahat_s - \Gamma \nu_s) ds$, and~\eqref{eq:star} becomes
  \begin{equation*}
    2 a \nu_T = - \Gamma q_T ,
  \end{equation*}
  the terminal condition in~\eqref{eq:fbsde}. Taking the differential of~\eqref{eq:star} and using $dq_t = \nu_t \, dt$ gives
  \begin{equation*}
    2a \, d\nu_t = - \Ahat_t \, dt + d\mathcal{M}_t .
  \end{equation*}
  By the martingale representation theorem for the innovation process~\cite[Theorem 3.1]{fujisaki1972stochastic}, $d\mathcal{M}_t = 2a \, Z_t \, d\widehat{W}_t$ for an $\Ffil$-adapted, square-integrable process $Z$. This is the backward equation in~\eqref{eq:fbsde}.

  \emph{Sufficiency.} Suppose that $(q, \nu, Z)$ solves~\eqref{eq:fbsde}. Integrating the backward equation from $t$ to $T$ and substituting the terminal condition and $q_T = q_t + \int_t^T \nu_s \, ds$ gives
  \begin{equation*}
    2 a \nu_t = - \Gamma q_t + \int_t^T \big( \Ahat_s - \Gamma \nu_s \big) ds - 2a \int_t^T Z_s \, d\widehat{W}_s .
  \end{equation*}
  Taking the conditional expectation given $\F_t$ gives~\eqref{eq:star}, so $\nu$ is optimal.
\end{proof}

\subsection{Ornstein--Uhlenbeck factor}
\label{app:ou}

We now solve~\eqref{eq:fbsde} for the Ornstein--Uhlenbeck factor by an ansatz.

\begin{proof}[Proof of Proposition~\ref{prop:ou}]
  We substitute the ansatz $2a \nu_t = g_{1,t} + g_2(t) q_t$ into~\eqref{eq:fbsde}, where $g_1$ is an $\Ffil$-adapted process and $g_2$ a deterministic function, with $g_{1,T} = 0$ and $g_2(T) = - \Gamma$ by the terminal condition in~\eqref{eq:fbsde}. Since $dq_t = (2a)^{-1} \big( g_{1,t} + g_2(t) q_t \big) dt$,
  \begin{equation*}
    2a \, d\nu_t = \big( dg_{1,t} + g_2(t) (2a)^{-1} g_{1,t} \, dt \big) + \big( \dot g_2(t) + g_2(t) (2a)^{-1} g_2(t) \big) q_t \, dt .
  \end{equation*}
  By~\eqref{eq:fbsde}, this equals $- \Ahat_t \, dt + 2a \, Z_t \, d\widehat{W}_t$. The terms in $q_t$ vanish if $\dot g_2 = - g_2 (2a)^{-1} g_2$ with $g_2(T) = - \Gamma$. Then $\tfrac{d}{dt} g_2^{-1} = (2a)^{-1}$, so that $g_2(t) = - \left(\Gamma^{-1} + (T - t)(2a)^{-1}\right)^{-1}= P(t)$. The remaining terms give
  \begin{equation}
    \label{eq:g1-eq}
    dg_{1,t} = - \big( P(t)(2a)^{-1} g_{1,t} + \Ahat_t \big) dt + 2a \, Z_t \, d\widehat{W}_t , \qquad g_{1,T} = 0 .
  \end{equation}
  We define the integrating factor $h(t) = 2a \, \Gamma^{-1} + (T - t) \, I = - 2a \, P(t)^{-1}$, so that $\dot h(t) = - I = h(t) P(t) (2a)^{-1}$. Then
  \begin{equation*}
    d \big( h(t) \, g_{1,t} \big) = \dot h(t) \, g_{1,t} \, dt + h(t) \, dg_{1,t} = - h(t) \Ahat_t \, dt + h(t) \, 2a \, Z_t \, d\widehat{W}_t .
  \end{equation*}
  We integrate from $t$ to $T$ and use $g_{1,T} = 0$, which gives
  \begin{equation*}
    h(t) \, g_{1,t} = \int_t^T h(u) \Ahat_u \, du - \int_t^T h(u) \, 2a \, Z_u \, d\widehat{W}_u .
  \end{equation*}
  Taking the conditional expectation given $\F_t$ gives
  \begin{equation*}
    g_{1,t} = \E\!\left[ \int_t^T h(t)^{-1} h(u) \, \Ahat_u \, du \;\Big|\; \F_t \right] .
  \end{equation*}
  For the Ornstein--Uhlenbeck factor, taking conditional expectations in~\eqref{eq:kalman} and solving the resulting ODE gives $\E[\Ahat_u \mid \F_t] = e^{-\kappa (u - t)} \Ahat_t$ for $u \ge t$, so that $g_{1,t} = R(t) \Ahat_t$ with $R$ in~\eqref{eq:P-R}. Substituting $g_1$ and $g_2 = P$ into the ansatz gives~\eqref{eq:optimal-rate}.
\end{proof}

\subsection{Markov chain factor}
\label{app:markov}

We now solve~\eqref{eq:fbsde} for the Markov chain factor, with the ansatz of Appendix~\ref{app:ou}.

\begin{proof}[Proof of Proposition~\ref{prop:markov}]
  The proof of Proposition~\ref{prop:ou} up to the expression for $g_{1,t}$ does not use the model of the factor. By~\eqref{eq:wonham} and $\Ahat^i_t = \theta(2p^i_t - 1)$,
  \begin{equation*}
    d\Ahat^i_t = -\lambda \Ahat^i_t \, dt + \eta_{ii}^{-1}\big(\theta^2 - (\Ahat^i_t)^2\big) \, d\widehat{W}^i_t .
  \end{equation*}
 Taking conditional expectations and solving the resulting ODE gives $\E[\Ahat_u \mid \F_t] = e^{-\lambda(u-t)} \Ahat_t$ for $u \ge t$. Hence $g_{1,t} = R(t)\Ahat_t$ with $R$ as in Proposition~\ref{prop:markov}, and the rate~\eqref{eq:optimal-rate} is optimal as in the proof of Proposition~\ref{prop:ou}.
\end{proof}

\section{Derivation of the portfolio forward-backward system}
\label{app:portfolio}

In this appendix, we prove Proposition~\ref{prop:portfolio-fbsde} by the martingale optimality principle. We work on $\Ffil$, where $dF_t = \Ahat_t \, dt + \eta \, d\widehat{W}_t$ by~\eqref{eq:innovation}.

\begin{proof}[Proof of Proposition~\ref{prop:portfolio-fbsde}]
  We seek $\Ffil$-adapted processes $(Y, Z)$, with $Y_T = 0$ and
  \begin{equation*}
    dY_t = - f_t \, dt + Z_t \, d\widehat{W}_t
  \end{equation*}
  for a driver $f_t$ to be determined, such that $\mathcal{M}^\pi_t = - (X^\pi_t)^\gamma e^{Y_t}$ is a supermartingale for every admissible strategy $\pi$, and a martingale for an optimal strategy $\pi^*$.

  We set $\vartheta_t = \eta^{-1} \Ahat_t$ and $\varpi_t = \eta\T \pi_t$, and write $X = X^\pi$. By~\eqref{eq:wealth}, $dX_t / X_t = \varpi_t\T \vartheta_t \, dt + \varpi_t\T d\widehat{W}_t$. By It\^o's formula,
  \begin{equation*}
    \frac{d(X_t^\gamma)}{X_t^\gamma} = \Big( \gamma \, \varpi_t\T \vartheta_t + \frac{\gamma (\gamma - 1)}{2} |\varpi_t|^2 \Big) dt + \gamma \, \varpi_t\T d\widehat{W}_t ,
  \end{equation*}
  while
  \begin{equation*}
    \frac{d(e^{Y_t})}{e^{Y_t}} = \Big( - f_t + \tfrac{1}{2} |Z_t|^2 \Big) dt + Z_t \, d\widehat{W}_t .
  \end{equation*}
  Applying the product rule gives
  \begin{equation*}
    \frac{d\mathcal{M}^\pi_t}{\mathcal{M}^\pi_t} = D^\pi_t \, dt + \big( \gamma \, \varpi_t\T + Z_t \big) d\widehat{W}_t ,
  \end{equation*}
  where
  \begin{equation*}
    D^\pi_t = - f_t + \tfrac{1}{2} |Z_t|^2 + \gamma \, \varpi_t\T \big( \vartheta_t + Z_t\T \big) + \frac{\gamma (\gamma - 1)}{2} |\varpi_t|^2 .
  \end{equation*}
  Since $\mathcal{M}^\pi_t < 0$, the supermartingale condition requires $D^\pi_t \ge 0$, with equality at the optimum. The expression depending on $\varpi_t$ is strictly convex because $\gamma < 0$. Its first-order condition gives
  \begin{equation*}
    \varpi^*_t = \frac{\vartheta_t + Z_t\T}{1 - \gamma} .
  \end{equation*}
  The optimal fractions are therefore $\pi^*_t = \eta^{-\top} \varpi^*_t$, which is~\eqref{eq:fraction-from-z}. Completing the square, we obtain
  \begin{equation*}
    D^\pi_t = \frac{\gamma (\gamma - 1)}{2} |\varpi_t - \varpi^*_t|^2
  \end{equation*}
  with
  \begin{equation*}
    f_t = \tfrac{1}{2} |Z_t|^2 + \frac{c}{2} \big| \vartheta_t + Z_t\T \big|^2 , \qquad c = \frac{\gamma}{1 - \gamma} ,
  \end{equation*}
  which is the driver in~\eqref{eq:portfolio-fbsde}, so that $D^\pi_t$ vanishes when $\varpi_t = \varpi^*_t$. Consequently, $\mathcal{M}^\pi$ is a local supermartingale for every $\pi\in\mathcal A$ and a local martingale for $\pi^*$. By the class $(D)$ assumption, $\mathcal{M}^\pi$ is a supermartingale and $\mathcal{M}^{\pi^*}$ is a martingale. As $Y_T=0$, we have $\mathcal{M}_T^\pi=U(X_T^\pi)$, and therefore
    \[
        J[\pi]
        =\mathbb E[\mathcal{M}_T^\pi]
        \leq \mathcal{M}_0^\pi
        =-X_0^\gamma e^{Y_0}
        =\mathbb E[\mathcal{M}_T^{\pi^*}]
        =J[\pi^*].
    \]
    This establishes the optimality of $\pi^*$.
\end{proof}

\section{Parameters, training configuration, and further results}
\label{app:results}

In the Ornstein--Uhlenbeck examples, we take $\kappa, \eta_A \in \R^{d \times d}$ given by
\begin{equation*}
  \kappa =
  \begin{pmatrix}
    1   & 0.3    &        &     \\
    0.3 & 1      & \ddots &     \\
        & \ddots & \ddots & 0.3 \\
        &        & 0.3    & 1
  \end{pmatrix} ,
  \qquad
  \eta_A = \varsigma
  \begin{pmatrix}
    1   &        &        &   \\
    0.2 & 1      &        &   \\
        & \ddots & \ddots &   \\
        &        & 0.2    & 1
  \end{pmatrix} ,
\end{equation*}
with a scale $\varsigma > 0$. Table~\ref{tab:parameters} lists the remaining parameters.
\begin{table}[H]
  \centering
  \small
  \caption{Model parameters.}
  \label{tab:parameters}
  \renewcommand{\arraystretch}{1.3}
  \begin{tabular}{@{}llll@{}}
    \toprule\toprule
    & execution (OU) & execution (Markov) & portfolio \\
    \midrule
    $\varsigma$ & $0.5$ & --- & $0.1/\sqrt{d}$ \\
    $\eta$ & $0.5 I_d$ & $0.5 I_d$ & $0.2 I_d$ \\
    $a$ & $0.5 I_d$ & $0.5 I_d$ & --- \\
    $b$ & $0.01 I_d$ & $0.01 I_d$ & --- \\
    $\alpha$ & $0.25 I_d$ & $0.25 I_d$ & --- \\
    $q_0$ & $(1, \dots, 1)\T$ & $(1, \dots, 1)\T$ & --- \\
    $\theta$ & --- & $0.5$ & --- \\
    $\lambda$ & --- & $1$ & --- \\
    $\bar{A}$ & --- & --- & $(0.05/\sqrt{d}) \, (1, \dots, 1)\T$ \\
    $\rho$ & --- & --- & $0.3 I_d$ \\
    $\gamma$ & --- & --- & $-3$ \\
    $X_0$ & $0$ & $0$ & $1$ \\
    $\Sigma_0$ & $0.125 I_d$ & --- & $(0.005/d) I_d$ \\
    \bottomrule\bottomrule
  \end{tabular}
\end{table}

Table~\ref{tab:settings} lists the training configuration. Paths of $(A, F)$ are simulated by the Euler--Maruyama scheme on the grid. The ten seeds differ in the training paths and in the initialization of the networks, and all runs share the same test paths. The filter network is a gated recurrent unit (GRU)~\citep{cho2014learning}. Its inputs are the rescaled increments $\Delta F_0 / \sqrt{\Delta t}, \dots, \Delta F_{i-1} / \sqrt{\Delta t}$ and the time $t_i$. The networks use the SiLU activation and are trained with the Adam optimizer. The backward networks are trained on batches of pairs (path, time), and an epoch is one pass over all such pairs.
\begin{table}[H]
  \centering
  \small
  \caption{Training configuration.}
  \label{tab:settings}
  \renewcommand{\arraystretch}{1.5}
  \begin{tabularx}{\textwidth}{@{}l>{\raggedright\arraybackslash}X@{}}
    \toprule\toprule
    time grid & $T = 1$, $N = 100$ \\
    test paths & $20{,}000$, shared by all runs \\
    seeds & ten, differing in the training paths and the initialization \\
    filter network & GRU of width $\max(64, 4d)$ ($400$ at $d = 50$ for the Markov chain factor), then two SiLU layers \\
    filter training & $K_A = 64{,}000$ steps ($128{,}000$ at $d = 20$ and $256{,}000$ at $d = 50$ for the Markov chain factor) of $M_A = 1024$ new paths; Adam, learning rate $10^{-3}$, decayed by a factor $0.3$ after each quarter of the steps \\
    backward networks & $\mathcal{N}_Y$ and $\mathcal{N}_Z$, three SiLU layers of width $64$ ($128$ at $d = 50$) \\
    backward training & $M = 20{,}000$ new paths at each outer iteration, $4$ epochs per Picard iteration, batch $1000$; Adam, learning rate $3 \cdot 10^{-4}$, decayed by a factor $0.9$ every $2{,}000$ steps and reset at each Picard iteration, gradient norm clipped at $1$ \\
    iterations & execution: $L = 50$ outer, $K = 1$ Picard; portfolio: $K = 50$ Picard \\
    $Z$ & execution: not needed; portfolio: computed as in Section~\ref{sec:method-z} \\
    \bottomrule\bottomrule
  \end{tabularx}
\end{table}

\begin{figure}[H]
  \centering
  \includegraphics[width=0.9\textwidth]{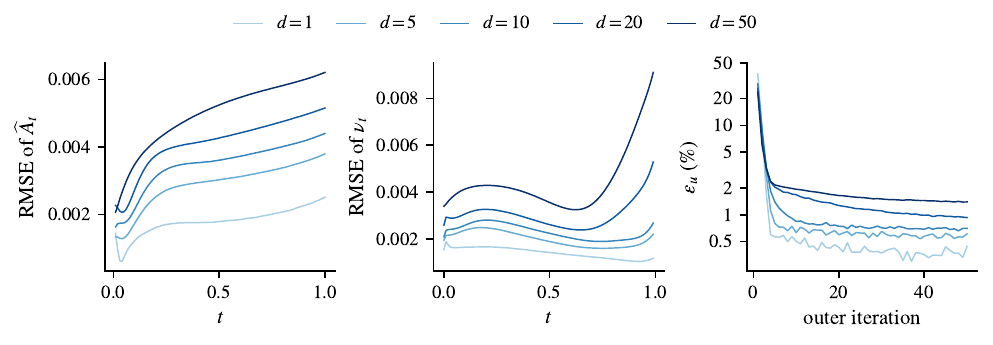}
  \caption{Errors in the execution example over time and over the iterations. The left panel shows the root mean square error per asset of the learned filter at each time. The middle panel shows the same error of the trading rate. The right panel shows the control error $\varepsilon_u$ after each outer iteration, on a logarithmic scale, on the first $5{,}000$ test paths. Each curve corresponds to one value of $d$ and is averaged over ten seeds.}
  \label{fig:execution-sources}
\end{figure}

\begin{figure}[H]
  \centering
  \includegraphics[width=0.9\textwidth]{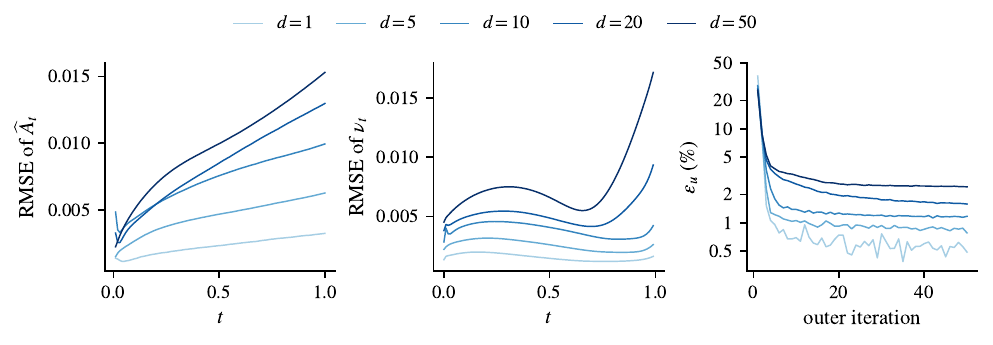}
  \caption{Errors in the execution example with a Markov chain factor over time and over the iterations, in the layout of Figure~\ref{fig:execution-sources}.}
  \label{fig:markov-sources}
\end{figure}

\begin{figure}[H]
  \centering
  \includegraphics[width=0.9\textwidth]{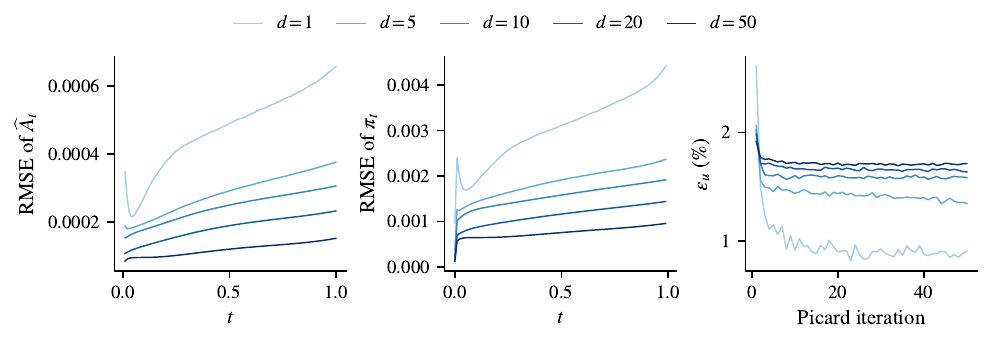}
  \caption{Errors in the portfolio example over time and over the iterations, in the layout of Figure~\ref{fig:execution-sources}. The middle panel shows the error of the portfolio fractions, and the right panel the control error after each Picard iteration.}
  \label{fig:portfolio-sources}
\end{figure}

Figures~\ref{fig:execution-sources}--\ref{fig:portfolio-sources} show the root mean square error per asset of the learned filter and of the control at each time $t_i$, $\big( \frac{1}{M d} \sum_{m=1}^M |x^{(m)}_{t_i} - x^{*,(m)}_{t_i}|^2 \big)^{1/2}$. They also show $\varepsilon_u$ after each iteration. In all three examples, the filter error grows over the horizon. For $d \ge 10$, the control error settles within forty outer iterations in execution and within ten Picard iterations in portfolio selection.

\begin{figure}[H]
  \centering
  \includegraphics[width=0.9\textwidth]{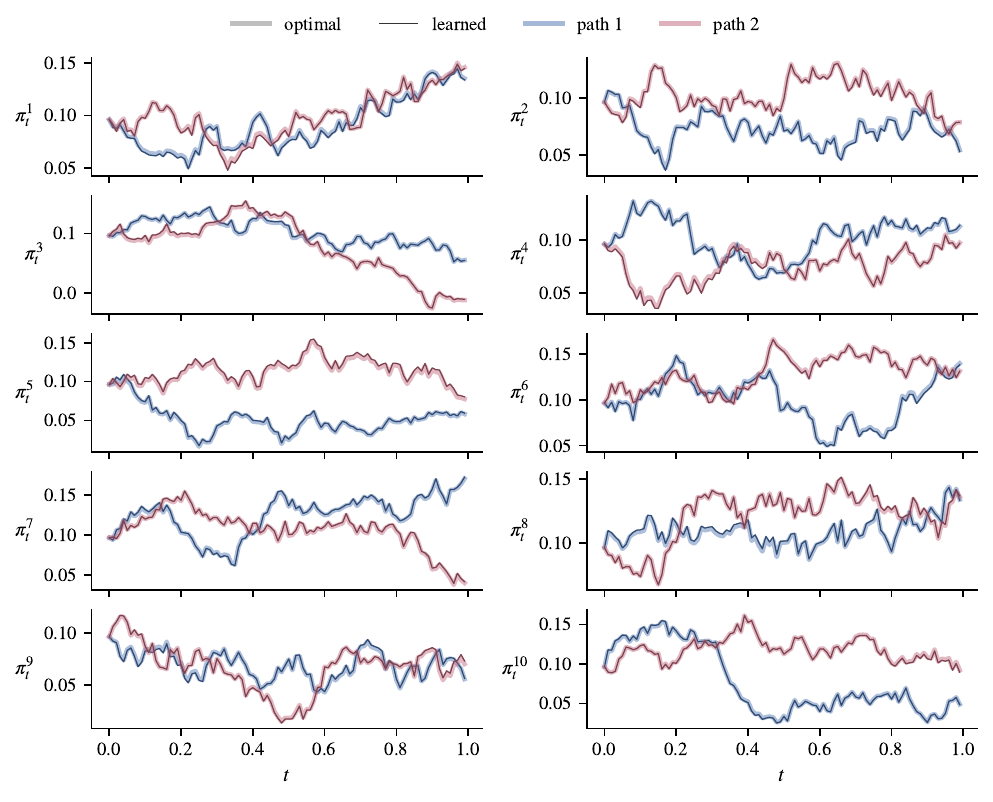}
  \caption{All components of the fractions in the portfolio example along the two test paths of Figure~\ref{fig:portfolio}, with $d = 10$. Each panel shows one asset, with the optimal fractions as thick lines and the learned fractions as lines, in the colour of the paths.}
  \label{fig:portfolio-fractions}
\end{figure}

Figure~\ref{fig:portfolio-fractions} shows all components of the fractions along the two test paths of Figure~\ref{fig:portfolio}.

Tables~\ref{tab:execution-absolute}--\ref{tab:portfolio-absolute} report the root mean square error per asset, $\| x - x^* \| / \sqrt{d}$, of the control and of the filter, with the norm of~\eqref{eq:errors}. In both execution examples, the absolute errors grow with $d$, as do the relative errors. In the portfolio example, they decrease with $d$, because the filter and the optimal fractions scale with $1/\sqrt{d}$, as do $\bar{A}$ and $\eta_A$.
\begin{table}[H]
  \centering
  \caption{Root mean square error per asset of the trading rate $\nu$ and of the filter in the execution example, in units of $10^{-3}$, with the learned and with the exact filter. Each entry is the mean $\pm$ standard deviation over ten seeds.}
  \label{tab:execution-absolute}
  \small\begin{tabular}{
  l
  S[table-format=1.2(2)]
  S[table-format=1.2(2)]
  S[table-format=1.2(2)]
}
\toprule
\toprule
 & \multicolumn{2}{c}{control} & \multicolumn{1}{c}{filter} \\
\cmidrule(lr){2-3} \cmidrule(lr){4-4}
$d$ & {learned} & {exact} & {learned} \\
\midrule
1 & 1.46(47) & 0.83(26) & 1.84(50) \\
5 & 2.01(25) & 1.57(23) & 2.97(12) \\
10 & 2.33(12) & 1.94(16) & 3.55(8) \\
20 & 3.08(18) & 2.79(21) & 4.20(6) \\
50 & 4.60(8) & 4.33(9) & 5.08(5) \\
\bottomrule\bottomrule
\end{tabular}

\end{table}

\begin{table}[H]
  \centering
  \caption{Root mean square error per asset of the trading rate $\nu$ and of the filter in the execution example with a Markov chain factor, in units of $10^{-3}$, with the learned and with the exact filter. Each entry is the mean $\pm$ standard deviation over ten seeds.}
  \label{tab:markov-absolute}
  \small\begin{tabular}{
  l
  S[table-format=1.2(2)]
  S[table-format=1.2(2)]
  S[table-format=2.2(2)]
}
\toprule
\toprule
 & \multicolumn{2}{c}{control} & \multicolumn{1}{c}{filter} \\
\cmidrule(lr){2-3} \cmidrule(lr){4-4}
$d$ & {learned} & {exact} & {learned} \\
\midrule
1 & 1.64(74) & 1.44(22) & 2.37(47) \\
5 & 2.62(20) & 2.28(26) & 4.66(13) \\
10 & 3.92(16) & 3.15(19) & 7.49(25) \\
20 & 5.30(37) & 4.79(44) & 8.85(58) \\
50 & 8.09(8) & 7.65(7) & 10.36(21) \\
\bottomrule\bottomrule
\end{tabular}

\end{table}

\begin{table}[H]
  \centering
  \caption{Root mean square error per asset of the fractions $\pi$ and of the filter in the portfolio example, in units of $10^{-3}$, with the learned and with the exact filter. Each entry is the mean $\pm$ standard deviation over ten seeds.}
  \label{tab:portfolio-absolute}
  \small\begin{tabular}{
  l
  S[table-format=1.3(3)]
  S[table-format=1.3(3)]
  S[table-format=1.2(2)]
}
\toprule
\toprule
 & \multicolumn{2}{c}{control} & \multicolumn{1}{c}{filter} \\
\cmidrule(lr){2-3} \cmidrule(lr){4-4}
$d$ & {learned} & {exact} & {learned} \\
\midrule
1 & 3.138(664) & 0.826(413) & 0.49(10) \\
5 & 1.888(194) & 0.767(90) & 0.29(3) \\
10 & 1.573(96) & 0.482(12) & 0.25(2) \\
20 & 1.152(55) & 0.249(15) & 0.19(1) \\
50 & 0.764(33) & 0.135(8) & 0.12(1) \\
\bottomrule\bottomrule
\end{tabular}

\end{table}

\bibliographystyle{chicago}
\bibliography{references}

\end{document}